\RequirePackage{ifpdf}
\documentclass[12pt,fleqn]{article}

\usepackage{soul}
\usepackage{tikz}
\usetikzlibrary{calc,quotes,angles,intersections,positioning,arrows.meta,shapes.geometric,fit,backgrounds}
\usepackage{pgfplots}
\pgfplotsset{compat=1.17}

\usepackage{booktabs}
\usepackage{array}
\usepackage{natbib}
\setcitestyle{citesep={,}}
\usepackage{url}
\usepackage{appendix}
\usepackage{amsfonts}
\usepackage{amsmath,amssymb}
\usepackage{bm}
\usepackage{mathtools}
\usepackage{graphicx}
\usepackage{setspace}
\usepackage{longtable}
\usepackage[T1]{fontenc}
\usepackage{makecell}
\usepackage{amsthm}
\usepackage{newpxtext,newpxmath}
\usepackage{caption}
\usepackage{xcolor}
\usepackage[ruled]{algorithm2e}
\usepackage{hyperref}
\usepackage{comment}
\usepackage{authblk}
\usepackage{epigraph}
\usepackage{subcaption}
\usepackage{microtype}
\usepackage[normalem]{ulem}
\usepackage[margin=2cm]{geometry}

\hypersetup{
    colorlinks=true,
    linkcolor=blue,
    citecolor=blue,
    urlcolor=cyan
}

\newcommand{\p}{\mathbf{p}}

\newcommand{\x}{\mathbf{x}}

\makeatletter
\renewcommand*{\@fnsymbol}[1]{\ifcase#1\or*\else\@arabic{\numexpr#1-1\relax}\fi}
\makeatother

\title{\Large \textbf{Defense Dynamics: A Quantitative Model of War\thanks{This paper was partially completed while Simon Scheidegger was a Research Fellow at the BIS. He gratefully acknowledges the BIS, and particularly Gianni Lombardo, for their hospitality. Emails: \href{mailto:galo.nuno@ie.edu}{galo.nuno@ie.edu}, \href{mailto:p.renner@lancaster.ac.uk}{p.renner@lancaster.ac.uk}, \href{mailto:dominic.rohner@unil.ch}{dominic.rohner@unil.ch}, and \href{mailto:simon.scheidegger@unil.ch}{simon.scheidegger@unil.ch.}}}}

\author[1]{\hspace{0.1in}Galo Nu\~no}
\author[2]{\hspace{0.1in}Philipp Renner}
\author[3]{\hspace{0.1in}Dominic Rohner}
\author[4]{\hspace{0.1in}Simon Scheidegger}
\affil[1]{IE University; CEMFI; CEPR}
\affil[2]{University of Lancaster}
\affil[3]{University of Lausanne; CEPR}
\affil[4]{University of Lausanne; Grantham Research Institute, LSE}

\date{\today}

\begin{document}

\setlength{\parskip}{0pt}
\setlength{\parindent}{15pt}

\begin{singlespace}
\maketitle
\vspace{-0.4in}
\begin{abstract}
It is hard to think of shocks more consequential in the long run than
major interstate wars. Yet, while past research has documented reduced-form
effects of war exposure on a series of specific dimensions, we lack
an overall understanding of how all bits and pieces fit together.
For gaining this big-picture understanding of the short- and long-run
macroeconomic effects of interstate war, we build the first computational
general-equilibrium framework of defensive war, allowing us to track
and quantify the joint evolution of key macroeconomic and military variables
during and after conflict. We identify an inter-temporal ``guns versus butter'' trade-off, which forces the government to sacrifice consumption by producing weapons in order to reduce wartime damage. Our model replicates the empirical evidence regarding aggregate dynamics during conflicts.
\end{abstract}
\medskip


\end{singlespace}

\clearpage

\setcounter{footnote}{1}

\epigraph{\textit{``Economically considered, war and revolution are always bad business.''}\\ Ludwig von Mises (1919)}

\section{Introduction}

\label{sec:introduction}

If one wanted to {compile a ranking} of the most
wasteful and harmful ways of spending humanity's resources, war would
rank at the top. Or to put it in the words of Dwight D. Eisenhower,
former army general and 34th U.S. president, ``Every gun that is
made, every warship launched, every rocket fired signifies, in the
final sense, a theft from those who hunger and are not fed (...)''
(``Chance for Peace'' speech in Washington, {April
16, 1953}).\footnote{If war is obviously wasteful, why does it occur? Academia's
answer to this famous ``war inefficiency puzzle'' is that factors
such as commitment problems and asymmetric information can lead to
the failure of peaceful bargaining and the onset of war. For a workhorse model of bargaining failure, see~\citet{fearon1995rationalist}.
For recent surveys, see, e.g.,~\citet{anderton2021mass,rohner2024mediation,rohner2026armed}.} While extensive research has examined which public policies prevent war (for a survey, see, e.g.,~\citealp{rohner2024peace}), the
macroeconomic trade-offs facing a country in an external conflict
have received far less attention. As discussed in more detail below,
existing studies on the macroeconomic consequences of interstate conflict
focus largely on reduced-form effects, leaving a gap in the literature
for a structural, computational macroeconomic model of defensive war.
This paper addresses that gap.

In this paper we develop, to the best of our knowledge, the first
quantitative general-equilibrium framework of defensive war, combining
a tractable macroeconomic model with battlefield attrition dynamics,
calibrating it to novel micro-data from the Russo-Ukrainian war, and
solving it globally via deep learning. As a heuristic device, we start
from the simplest possible setting, but show robustness to various
extensions. A country is populated by a representative household that
consumes a final good and supplies labor in a frictionless labor market.
The final good aggregates a variety of differentiated goods. Each
good is produced by a single firm using labor. Firms face aggregate
productivity and cost-push shocks. The government collects income
taxes from households, faces some expenditure needs, and
chooses how much it wants to spend on weapons.

At a random {date, the} country is unexpectedly attacked
by a foreign {adversary.} During {the
conflict,} the enemy destroys domestic {armaments}
according to a \citet{Lanchester1956MathematicsWarfare} {attrition
process, in which the depletion of an army's weapon stock is proportional
to the opponent's stock. Consistent with the empirical evidence cited
below, we assume that war reduces total factor productivity (TFP)
in proportion to the ratio of the enemy's weapon stock to the domestic
stock.} The {conflict} ends stochastically, {transitioning
back to} peace. In the baseline model, the government's active fiscal instrument is military expenditure, financed on the margin by issuing public debt; the government sets this spending optimally under discretion. We assume without loss of generality
that the {adversary} has deep pockets and can indefinitely
sustain a constant war effort regardless of {its}
losses. {Conceptually, our framework parallels integrated assessment
models in climate economics \citep[see, e.g.,][for a recent review]{annurev:/content/journals/10.1146/annurev-economics-091124-045357}
by coupling physical laws of attrition and damage with optimizing
macroeconomic dynamics (see Figure~\ref{fig:model_schematic} for
a schematic overview).} Because the transition between war and peace
introduces large discontinuities, we solve the stochastic
equilibrium globally using Deep Equilibrium Nets \citep{AzinovicEtAl}.

We calibrate the model to replicate some key stylized facts regarding
{average war} length and impact on TFP from \citet{federle2026price},
and the Lanchester model is calibrated using a novel quarterly dataset
of visually confirmed battlefield losses and equipment inventories
from the Russo-Ukrainian war (2022--2025), yielding attrition estimates
consistent with the historical evidence in \citet{vandenbroucke_economic_2025}.

Turning to the quantitative results, weapons production rises gradually
from a peacetime floor of $3.5\%$ to roughly $16\%$ of steady-state
output over four years of war. This response reflects an intertemporal
``guns versus butter'' trade-off: reallocating resources to weapons
reduces consumption today but sustains the domestic stockpile and
limits future war damage. Adjustment costs constrain the speed of
the military buildup, so battlefield losses initially exceed replacement.
The domestic weapons stock therefore falls before stabilizing as
production expands. Despite the increase in weapons production, war
damage continues to accumulate, depressing productivity and increasing
the economic burden of a prolonged conflict.

Moving to macroeconomic variables, output declines progressively from
the onset of war. Winston Churchill's warning of war consisting of
``blood, toil, tears, and sweat'' is borne out by the evolution of consumption
and labor. In particular, consumption declines by around 10 {percentage
points (p.p.)} after three years, and labor supply is mobilized for
{weapons} production, remaining a fifth higher than
{pre-war levels} in a protracted conflict. The economic price
of war is paid by harder work and reduced leisure and consumption. The macrodynamics are in line with the empirical evidence collected by \citet{balima2026macroeconomics,federle2026price} and \citet{benmelech2025economic}.

Further, the economy is crippled persistently
by sluggish productivity. In particular, TFP drops continuously by
more than a quarter after a {three-year} period.
Moreover, precautionary saving initially depresses the real rate by
7 p.p. and lowers {the debt-to-GDP ratio} by 12 p.p.
in the first three years before both rise later in the war.

Once hostilities end, post-war reconstruction unfolds gradually: weapons stockpiling, as well as war {damage,} continuously
move back to pre-war levels, while TFP, output{,}
and consumption gradually recover, and labor levels continuously drop.
However, the pre-war levels remain out of reach (at least in the {medium
run}), with post-conflict reconstruction being characterized by persistently
lower TFP, output, and consumption and higher labor levels. Peacetime
dynamics are also characterized by a jump in the real interest rate at the onset of peace and a continuous increase in public
debt even in the post-war period.

Then we extend the model by considering sticky prices, resulting in
monetary policy being no longer neutral. The intuition is simple:
monetary policy may help the government in its war effort by stimulating
the economy during war. In our setting, the government faces a time-inconsistency problem,
wanting to create surprise inflation to reduce the distortions due
to monopolistic competition, taxes on wages and government spending on public goods. We calibrate the labor subsidy such that
optimal inflation is 2\% during {peacetime}.
During {wartime}, the subsidy is set to zero, for
the purpose of collecting more resources for the war effort. The price
tag of this is higher markup distortion and inflation. In particular,
inflation rises from $2\%$ to around $5\%$ (corresponding
to a $28\%$ price-level increase over 5 years),
eroding debt via the Fisher effect.

Our analysis provides a rationale for the wartime inflation
increases documented by the literature.
The mechanism operates as follows: withdrawing the labor subsidy increases markup distortions and
strengthens the incentive to inflate, while unexpected inflation reduces
the real value of outstanding nominal liabilities. Higher inflation
and lower subsidy payments lead to a larger decline in the debt-to-GDP
ratio than in the flexible-price baseline. The fiscal savings from
withdrawing the subsidy come with real costs, however: lower labor
demand causes a sharper initial fall in output and consumption and
slows weapons production, exposing the economy to greater war damage.
The analysis thus highlights how domestic fiscal and monetary
policy jointly shape military capacity.

Our current contribution is embedded in several strands of the literature.
First, our paper relates to the literature on the economics of conflict,
focusing on the \textit{causes} and fighting patterns of interstate
wars, including on the impact of international trade and alliances
\citep{martin2008make,jackson2015networks}, of institutions \citep{conconi2014democratic,krainin2022dyadic}
and of (primary) commodities and ethnicity \citep{caselli2015geography,spolaore2016war,federle2024wins}.\footnote{{The booming field of geoeconomics is also relevant}
(for a survey, see \citealp{mohr2025geoeconomics}).}

In contrast to the above papers{,} our current contribution
focuses on the macroeconomic \textit{consequences} of interstate wars.
There are only {a} few papers that partially share
our thematic emphasis.
In particular, \citet{federle2026price} implement an analysis based
on local projections and introduce a structural model where war destruction
is treated as an exogenous shock, while \citet{benmelech2025economic}
carry out an investigation based on {difference-in-differences}
regressions and event studies, and \citet{chupilkin2022economic}
apply synthetic control methods.\footnote{{Additional reduced-form studies examine the effects
of war on} identity and nation-building {\citep[see][and the survey by \citealp{rohner2025economics}]{abramenko2026war}}
and {on} fiscal outcomes \citep{marzian2026guns}.} In contrast to these reduced-form estimations, our computational
general-equilibrium model allows {us} to investigate
the two-way interplay between military and macroeconomic mechanisms
at work, quantify variable dynamics{,} and perform
{counterfactual} simulations. {Other macroeconomic papers related to interstate wars study, among
others, international lending \citep{pflueger2024global,de2025violent,horn2026states},
expectations and forecasts \citep{gorodnichenko2025macroeconomic},
the defense sector \citep{ilzetzki2025guns}, spending as a deterrence
tool \citep{ValaitisVilla25,basso2026peace}, inequality \citep{luetticke2025great},
and the role of trade \citep{couttenier2024gravity,mayer2025fragmentation,korovkin2026supply}.} Our framework can be extended to include additional mechanisms, such
as international borrowing, capital destruction{,}
and human casualties, among others. {Overall,} to
the best of our knowledge{,} we have built the first
computational {general-equilibrium model} allowing
{us} to study the macroeconomic consequences of defensive
warfare for a broad range of outcomes.

The remainder of the paper is organized as follows: Section \ref{sec:Lanchester_computation} describes the data and statistical methods used to estimate the Lanchester model of combat, Section \ref{sec:model}
{presents} the quantitative model, while Section
\ref{sec:Calibration-and-numerical} provides detailed information
about the calibration {and numerical solution method}.
Next, Section \ref{sec:results} {presents} the quantitative
results, whereas Section \ref{sec:Introducing-monetary-policy}
extends the setting to monetary policy. Finally, Section~\ref{sec_conclusion} concludes. The Online Appendix details the deep learning solution algorithm and numerical accuracy diagnostics (Online Appendix~\ref{sec:DEQN-algorithm}), derives the policy Lagrangians and first-order conditions (Online Appendix~\ref{sec:war-first-order-conditions}), provides additional sensitivity plots (Online Appendix~\ref{sec:additional_plots}), and extends the combat estimation to a dynamic attacker stockpile (Online Appendix~\ref{sec:dyn_attacker}).

\section{The Lanchester model of combat}
\label{sec:Lanchester_computation}

In this section, we specify and estimate the combat module that underpins our macroeconomic framework. Section~\ref{sec:var_construction} details the construction of our quarterly dataset from the Russo-Ukrainian war, combining visually confirmed equipment losses with military inventories, defense expenditures, and foreign arms deliveries. Finally, Section~\ref{sec:lancaster_estimation} presents the Bayesian estimation of the attrition parameters and weapon stocks.

\subsection{The model}
\label{sec:lancaster_model}
The first step in building a quantitative model of war is a model
of combat. We assume that each country tries to destroy the weapons
of its opponent according to a Lanchester model (\citealp{Lanchester1956MathematicsWarfare}).
This is a standard model of combat taught in military academies. There
are two Lanchester models: (i) the linear one is typically employed
to {describe} ancient combat with spears and swords;
(ii) the quadratic model is typically employed to describe modern
warfare with firearms and vehicles. Other common models of combat, such as the ``salvo'' model of naval
warfare, can be recast as quadratic Lanchester models including
defense capabilities (\citealp{Hughes1995}).

We consider a quadratic model. There are two countries at war, the
home country and the foreign one. The foreign country is the aggressor
(`enemy'), and the home country the defender. The stock of weapons
of the home country $Z_{t}$ follows the law of motion:
\begin{equation}
Z_{t}=\left(1-\delta\right)Z_{t-1}+X_{t}-L_{t},\label{eq:Z_LoM}
\end{equation}
where $\delta$ is the depreciation rate, and losses $L_{t}=\phi_{t}Z^{*}_{t-1}$
are the destruction of weapons by the enemy. The Lanchester variable
$\phi_{t}$ determines how much foreign weapons $Z^{*}_{t}$ destroy
domestic ones. We assume $\phi_{t}=0$ in peace, and $\log(\phi_{t})\sim N(\mu^{\phi},(\sigma^{\phi})^{2})$
during {wartime}. Similarly, the stock of weapons
of the foreign country follow the law:
\[
Z^{*}_{t}=\left(1-\delta\right)Z^{*}_{t-1}+X^{*}_{t}-\phi^{*}_{t}Z_{t-1}.
\]

\subsection{Variable construction}
\label{sec:var_construction}

We rely on new empirical evidence to calibrate the Lanchester law
of combat (\ref{eq:Z_LoM}) using a novel quarterly dataset covering
the Russo-Ukrainian war from February 2022 to December 2025. Our main
contribution is to exploit the unprecedented availability of visually
confirmed battlefield losses, compiled by Oryx (\citealp{drake_leedrake5russia-ukraine_2026}),
which allows us to estimate the rate of military attrition in a modern
land war. We combine these observations with detailed inventories
of tanks, {armored} vehicles, and artillery from
the IISS Military Balance \citep{studies_iiss_military_2021,studies_iiss_military_2022,studies_iiss_military_2023,studies_iiss_military_2024,studies_iiss_military_2025,studies_iiss_military_2026},
military expenditure data from {SIPRI} (\citealp{sipri_milex_2024}),
and information on foreign equipment deliveries from the SIPRI Arms
Transfers Register (\citealp{sipri_armstransfers_2024}).

We do not observe the inflows $X_{t}$ directly {because}
we conduct our calculation over a {weighted measure
as explained below,} and we neither know how much money is {spent}
on heavy equipment {(a military secret)} nor {what
the conversion rate from money spent} to our score is. Thus, we model inflows
as\footnote{We also consider in the first year the observed weapons drawdowns
from domestic storage. Data come from the \emph{Military Balance}
(MB), described below. The MB ceased reporting Ukrainian ``in store''
ground counts after MB2022 due to confidentiality reasons, so no separate
storage drawdown series is imputed after that. We omit the drawdowns from the equation due to readability.}
\begin{equation}
X_{t}=\alpha\,S_{t}+F_{t},\label{eq:app_X}
\end{equation}
where $S_{t}$ is Ukraine's real military expenditure, and $F_{t}$
the value of foreign heavy equipment delivered by partner countries.
Notice that only part of a military budget is used to buy or refurbish
heavy ground equipment: most of it pays for personnel, ammunition,
fuel and other items outside our scope. The parameter $\alpha$ is
the share of the budget that gets converted into our {weighted}
score. To simplify the problem, we assume that the foreign country
is large enough to guarantee that $X^{*}_{t}=\delta Z^{*}+\phi^{*}_{t}Z_{t-1}$,
so that the weapons of the foreign country (that is Russia's in the
data) remain constant at $Z^{*}$. We fix the depreciation rate at the model's value,
$\delta=2.5\%$ per quarter.

Every term in equations (\ref{eq:Z_LoM})
and (\ref{eq:app_X}) is observed except $\phi_{t}$, $\alpha$, and $Z_{t}$. To obtain them,
we need to construct the observed variables $L_{t}$, $S_{t}$, $F_{t}$ and observed inventory counts $\tilde Z_k,\tilde Z_k^*$.

\paragraph{Valuation.}

To ensure comparability across different weapon systems, we value
military equipment using SIPRI's trend-indicator values (TIV) \citep{sipri_armstransfers_2024},
expressed in constant 2021 US dollars. It values each weapon system
by its production cost and military capability rather than by its
sale price. We make this choice since we use this value in a combat
equation and so want to include some measure of the {equipment's}
effectiveness. We convert TIV into 2021 US dollars using as a reference
price the average cost of a second-hand Leopard~2A4, \$2.14\,million
in 2021 \citep{trebesch2023ukraine} with a TIV of 1.6. Therefore,
one TIV unit is worth \$1.34 million.\footnote{Pre-war legacy inventories are valued using the model mix in \citet{studies_iiss_military_2022}
(an average pre-war Ukrainian tank is worth \$1.63\,million and an
average active Russian tank \$2.14\,million), while Western systems
entering Ukraine's inventory are valued at their own SIPRI TIVs.} All values are then divided by Ukraine's {pre-war}
GDP.

\paragraph{Losses $L_{t}$.}

We use the visually confirmed equipment losses compiled by the {open-source}
intelligence platform Oryx (see {\citealp{janovsky2022attack}}
for the initial article and {\citealp{drake_leedrake5russia-ukraine_2026}
for the up-to-date dataset}), restricted to heavy ground equipment:
tanks, {armored} fighting vehicles, self-propelled
and towed artillery, and multiple rocket launchers. Oryx uses photo
and video evidence of destroyed Russian and Ukrainian equipment, published
by either side, and satellite images to compile this {database}.
They try to avoid double counting: for example{,}
when they cannot determine a piece of equipment's origin (potentially
captured and so counted as a loss for one side){,}
it is not counted as a loss in the data. We take quarterly differences
of the cumulative counts, keeping downward revisions, and value each
group's losses at the time-varying average TIV unit value of the active
fleet (interpolated across \emph{Military Balance} editions so Ukrainian
losses reflect the growing Western share of the active inventory).
Over the sample period, Ukraine's ground losses amount to \$4.3\,billion.

Losses in the model are
\begin{equation}
\log\left(L_{t}\right)=\log\left(\phi_{t}Z^{*}\right)=\log Z^{*}+\mu^{\phi}+\sigma^{\phi}\varepsilon_{t},\qquad\varepsilon_{t}\sim\mathcal{N}(0,1).\label{eq:app_loss}
\end{equation}
This is a weighted regression of log loss rates on a constant, where
the intercept equals $\log Z^{*}+\mu^{\phi}$ and the residual standard
deviation is $\sigma^{\phi}$.\footnote{The shorter opening quarter receives an adjustment $36/91$ scaling it down with the number of days left in the quarter. We omit the scaling for readability.}  Losses alone identify $\sigma^{\phi}$, but not $\mu^{\phi}$ separately
from $Z^{*}$.

\paragraph{Military expenditure $S_{t}$.}

We take Ukraine's military expenditure in local currency from SIPRI
\citep{sipri_milex_2024}, deflate it with Ukraine's GDP deflator
from the World Bank to 2021 prices, and convert it at the 2021 average
exchange rate (27.29 hryvnia per dollar). This gives \$36.5\,{billion}
in 2022, \$54.1\,{billion} in 2023, \$52.6\,{billion}
in 2024, {and} \$62.0\,{billion}
in 2025, all expressed in 2021 dollars, spread uniformly over the
months of each year.

\paragraph{Foreign deliveries $F_{t}$.}

We use the deliveries to Ukraine recorded in the SIPRI Arms Transfers
Register \citep{sipri_armstransfers_2024}, mapped to the same five
heavy ground groups as in the stock counts and the losses. The register
covers only transfers from abroad, so domestically produced Ukrainian
systems are not included. Each delivery is valued at the TIV per unit
that SIPRI assigns to the deal. SIPRI reports only the number delivered
and the years of delivery, so we split each deal's deliveries evenly
across its delivery years and each year's share evenly across its
months (March--December for 2022). Over the sample this amounts to
\$5.0\,billion at TIV.

\paragraph{Home stock counts $Z_{t}$.}

The IISS \emph{Military Balance} reports each year how many tanks,
{armored} vehicles and artillery pieces each army
holds. Valued on the same TIV basis, these counts are noisy measurements
of the stock and we use them to anchor our estimate annually:
\begin{equation}
\log\tilde{Z}_{k}=\log Z_{\tau_{k}}+o_{k},\qquad o_{k}\sim\mathcal{N}(0,\sigma^{2}_{\text{obs,UA}}),\label{eq:app_anchor}
\end{equation}
where $\tilde{Z}_{k}$ is the valued count of edition $k$ and $\tau_{k}$
its data cut-off date. Because the pre-war edition (MB2022) has a
cut-off of {November~30, 2021 (85 peacetime days
before February~24, 2022),} we anchor $Z_{\text{Nov 2021}}$ to MB2022
and evolve it forward across those peacetime days with depreciation
$\delta$ and domestic procurement $\alpha S_{\text{pre}}$ to obtain
$Z_{0}$ at war start. Together with the wartime editions, this identifies
$Z_{0}$ and $\alpha$.

\paragraph{Enemy stock counts $Z^{*}$.}

The same \emph{Military Balance} counts for Russia measure $Z^{*}$
with separate observation noise $\sigma_{\text{obs,RU}}$, $\log\tilde{Z}^{*}_{k}=\log Z^{*}+o^{*}_{k}$,
so $Z^{*}$ is centered on the geometric mean of the 5 Russian valuations.
With $Z^{*}$ pinned down, the intercept of equation~\eqref{eq:app_loss} identifies $\mu^{\phi}$.

\subsection{Estimation}
\label{sec:lancaster_estimation}

We estimate the model using Bayesian methods. In particular, we consider
a No-U-Turn sampler \citep{hoffman2014no} with four chains of 1{,}500
draws after 1{,}500 warm-up draws, using the {Python}
library {NumPyro} \citep{phan2019composable}. All
priors are proper, weakly informative and independent of the sample
data: $\mu^{\phi}\sim\mathcal{N}(-3,2^{2})$, $\sigma^{\phi}\sim\text{Half-Normal}(1)$,
$\alpha\sim\text{Half-Normal}(0.1)$, $\sigma_{\text{obs,UA}}\sim\text{Half-Normal}(0.15)$,
$\sigma_{\text{obs,RU}}\sim\text{Half-Normal}(0.25)$, and $\log Z_{\text{Nov 2021}},\log Z^{*}\sim\mathcal{N}(-1.6,1.5^{2})$
in log quarterly-normalized-GDP units.
All chains converge.

\begin{table}[!th]
\centering
\begin{tabular}{lcc}
\toprule
Parameter & Posterior mean & 90\% credible interval\tabularnewline
\midrule
Lanchester constant, mean of $\log\phi$: $\mu^{\phi}$ & $-3.788$ & $[-3.986,\ -3.586]$\tabularnewline
Lanchester constant, s.d.\ of $\log\phi$: $\sigma^{\phi}$ & $0.301$ & $[0.217,\ 0.420]$\tabularnewline
Mean Lanchester constant $\mathbb{E}[\phi]$ & $0.0239$ & $[0.0195,\ 0.0293]$\tabularnewline
Enemy stock relative to home war-start stock $Z^{*}/Z_{0}$ & $4.06$ & $[2.95,\ 5.36]$\tabularnewline
Home war-start stock $Z_{0}$ (bn 2021 USD) & $3.04$ & $[2.35,\ 3.83]$\tabularnewline
Enemy stock $Z^{*}$ (bn 2021 USD) & $12.1$ & $[10.3,\ 14.0]$\tabularnewline
Budget share into heavy equipment $\alpha$ & $0.0169$ & $[0.0086,\ 0.0260]$\tabularnewline
Ukraine stock measurement error $\sigma_{\text{obs,UA}}$ & $0.193$ & $[0.115,\ 0.306]$\tabularnewline
Russia stock measurement error $\sigma_{\text{obs,RU}}$ & $0.204$ & $[0.111,\ 0.357]$\tabularnewline
Depreciation $\delta$ (fixed) & $0.025$ & ---\tabularnewline
\bottomrule
\end{tabular}
\caption{{Bayesian posterior estimates of the quarterly Lanchester combat model with constant enemy weapon stock $Z^{*}$ (Russo-Ukrainian war, February 2022--December 2025). Columns report posterior means and 90\% credible intervals. Re-estimating at a monthly frequency yields consistent attrition and stock ratios ($\mu^{\phi}=-4.936$, $\sigma^{\phi}=0.482$, implying $\mathbb{E}[\phi]\approx 0.0081$ per month, and $Z^{*}/Z_{0}=4.04$).}}
\label{tab:app_lanchester}
\end{table}

Table~\ref{tab:app_lanchester} reports the estimates. The Lanchester
constant has $\mu^{\phi}=-3.788$ and $\sigma^{\phi}=0.301$. The
enemy's stock is $4.06$ times Ukraine's war-start stock. Together
they reproduce the observed losses: the implied mean quarterly loss,
$\mathbb{E}[\phi]Z^{*}$, is 9.5\% of $Z_{0}$, against 9.3\% in the
data. We find a mean quarterly Lanchester coefficient
of $0.024$, with a standard deviation of approximately $0.0073$.
These estimates are broadly consistent with those obtained by \citet{vandenbroucke_economic_2025}
for the Pacific War in World War II, who reports mean Lanchester coefficients
of $0.026$ for American forces and $0.035$ for Japanese forces.
However, our estimated volatility is substantially lower than his
corresponding standard deviations of $0.036$ and $0.027$, respectively,
potentially reflecting differences between the attrition of relatively
few large naval vessels and that of more numerous ground vehicles.

\begin{figure}[h!]
\centering \includegraphics[width=1\linewidth]{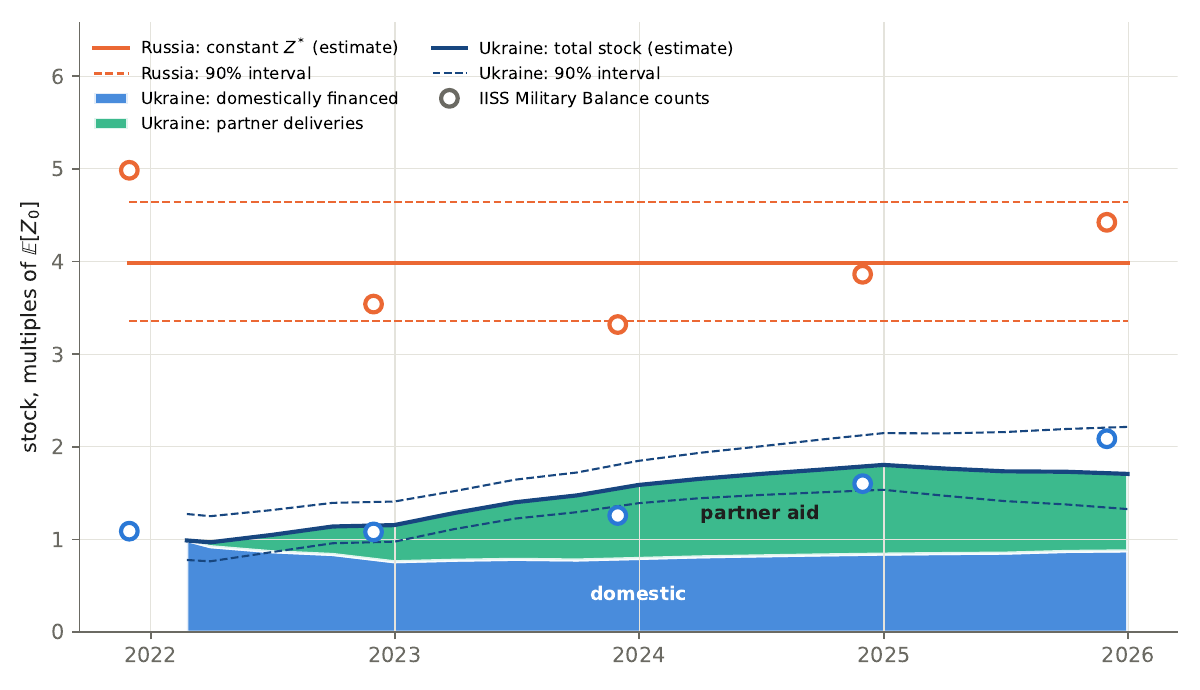}
\caption{{Estimated Ukrainian stocks of heavy ground equipment (February 2022--December 2025) in multiples of the posterior mean war-start stock $\mathbb{E}[Z_{0}]$. The solid blue line plots the posterior median total stock (dashed lines: 90\% credible interval), decomposed into domestically financed (blue area) and foreign-delivered (green area) equipment. Circles denote TIV-valued IISS \emph{Military Balance} inventory counts (see Section~\ref{sec:var_construction} for variable construction).}}
\label{fig:stocks_data}
\end{figure}

Figure~\ref{fig:stocks_data} shows the estimated stocks {normalized}
by $\mathbb{E}[Z_{0}]$. Ukraine's stock is split into a domestically
financed part and a part delivered by partner countries. Assuming
both parts depreciate at the same rate and bear losses in proportion
to their size, foreign deliveries make up 49\% of Ukraine's stock
by the end of 2025.

\section{A model of a country in a defensive war}
\label{sec:model}

We lay out the model in five parts. Section~\ref{subsec:households}
introduces the representative household's preferences and intertemporal
budget constraint. Section~\ref{subsec:firms} outlines the production
structure for final- and intermediate-good firms facing cost-push
shocks. Section~\ref{subsec:market_clearing_gov} specifies the aggregate market
clearing conditions and details the government's fiscal
choices, weapons expenditure, and debt accumulation. Section~\ref{subsec:war_peace_dynamics}
formalizes the stochastic war and peace dynamics, incorporating equipment
attrition via the Lanchester model and endogenous TFP destruction.
 Finally, Section~\ref{subsec:discretionary_flex}
presents the government's recursive optimization problem under discretion
and flexible prices.

\subsection{Households}
\label{subsec:households}

Households consume goods $c_{t}$ and supply labor $h_{t}$ to firms.
Households maximize expected discounted utility
\[
\mathbb{E}_{0}\left[\sum^{\infty}_{t=0}\beta^{t}u\left(c_{t},h_{t}\right)\right]
\]
subject to the budget constraint
\begin{equation}
c_{t}+B_{t}=\left(1-\tau\right)w_{t}h_{t}+\left(1+r_{t-1}\right)B_{t-1}+\left(1-\tau\right)\Pi_{t},\label{eq:household_budget}
\end{equation}
where $u\left(c_{t},h_{t}\right)=\frac{c^{1-\gamma}_{t}}{1-\gamma}-\frac{h^{1+\omega}_{t}}{1+\omega}$
is instantaneous utility, $w_{t}$ is the real wage, $B_{t}$ denotes holdings
of a one-period bond paying real interest rate $r_{t}$, $\Pi_{t}$
denotes profits from monopolistic producers, and $\tau$ is a constant income tax rate.

The household's first-order conditions for consumption, domestic bonds, and labor supply are
\begin{align}
\lambda_{t} & = c^{-\gamma}_{t},\label{eq:household_opt_c}\\
1 & =\mathbb{E}_{t}\left[\Lambda_{t,t+1}\left(1+r_{t}\right)\right],\label{eq:household_opt_b}\\
-u_{h}\left(c_{t},h_{t}\right) & =\left(1-\tau\right)w_{t}u_{c}\left(c_{t},h_{t}\right),\label{eq:household_opt_h}
\end{align}
where $\lambda_{t}=u_{c}(c_{t},h_{t})$ is the marginal utility of consumption and $\Lambda_{t,t+k}\equiv\beta^{k}\frac{u_{c}\left(c_{t+k},h_{t+k}\right)}{u_{c}\left(c_{t},h_{t}\right)}$
is the stochastic discount factor between periods $t$ and $t+k$.

\subsection{Firms}
\label{subsec:firms}

\paragraph{Final-good firms.}

A representative competitive firm assembles a homogeneous final good $y_{t}$
from differentiated varieties indexed by $j\in[0,1]$, purchased from
intermediate-good producers. The firm chooses $y_{t}(j)$ to minimize
$\int^{1}_{0}p_{t}(j)y_{t}(j)\,dj$ subject to
\[
y_{t}=\left[\int^{1}_{0}y_{t}(j)^{\frac{\epsilon-1}{\epsilon}}\,dj\right]^{\frac{\epsilon}{\epsilon-1}},
\]
where $\epsilon>1$ is the elasticity of substitution across varieties.
Cost minimization yields the demand schedule for variety $j$,
\begin{equation}
y_{t}(j)=\left(\frac{p_{t}(j)}{p_{t}}\right)^{-\epsilon}y_{t},\label{eq:demand_j}
\end{equation}
and the aggregate price index
\begin{equation}
p_{t}=\left\{ \int^{1}_{0}\left[p_{t}(j)\right]^{1-\epsilon}\,dj\right\} ^{\frac{1}{1-\epsilon}},\label{eq:price_index}
\end{equation}
where $p_{t}(j)$ is the nominal price of variety $j$ and $p_{t}$ is
the nominal price of the final good. In the baseline model, prices are
flexible and we normalize $p_{t}=1$; we relax this assumption in Section~\ref{sec:Introducing-monetary-policy}.

\paragraph{Intermediate-good firms.}

A continuum of monopolistically competitive firms produces differentiated
varieties $j\in[0,1]$ using labor according to the linear technology
$y_{t}(j)=A_{t}h_{t}(j)$, where aggregate total factor productivity
(TFP) $A_{t}$ is specified below. Firms receive a labor subsidy $\bar{\tau}_{t}$
that partially offsets steady-state distortions from monopolistic
competition, wage taxation, and public spending, and face temporary
cost-push shocks $\xi_{t}$ following
\[
\xi_{t}=\rho^{\xi}\xi_{t-1}+\varepsilon^{\xi}_{t},\qquad\varepsilon^{\xi}_{t}\sim \mathcal{N}\left(0,(\sigma^{\xi})^{2}\right).
\]
Minimizing effective labor cost $\left(1-\bar{\tau}_{t}+\xi_{t}\right)w_{t}h_{t}(j)$
yields total cost $\Psi\left(y_{t}(j)\right)\equiv\left(1-\bar{\tau}_{t}+\xi_{t}\right)w_{t}\frac{y_{t}(j)}{A_{t}}$.

Taking the demand schedule \eqref{eq:demand_j} as given, firm $j$ chooses
$p_{t}(j)$ to maximize real profits $\Pi_{t}(j)\equiv\frac{p_{t}(j)}{p_{t}}y_{t}(j)-\Psi\left(y_{t}(j)\right)$.
The resulting optimal pricing condition is $\frac{p_{t}(j)}{p_{t}}=\mathcal{M}w_{t}\left(1-\bar{\tau}_{t}+\xi_{t}\right)A^{-1}_{t}$,
where $\mathcal{M}\equiv\frac{\epsilon}{\epsilon-1}$ is the gross markup.
In a symmetric flexible-price equilibrium, $p_{t}(j)=p_{t}$ for all $j$, so
\begin{equation}
1=\mathcal{M}w_{t}\left(1-\bar{\tau}_{t}+\xi_{t}\right)A^{-1}_{t}.\label{eq:flex_price_optimal}
\end{equation}
The labor subsidy $\bar{\tau}_{t}$ is regime-dependent: in peacetime it
equals a constant $\bar{\tau}$ (set to zero in the flexible-price baseline
and calibrated in Section~\ref{sec:Introducing-monetary-policy}), whereas
in wartime it is set to zero as fiscal resources are redirected toward defense.

\subsection{Market clearing conditions and government}
\label{subsec:market_clearing_gov}

Aggregate goods market clearing requires
\begin{equation}
y_{t}=c_{t}+X_{t}+G_{t}+\Phi(X_{t},X_{t-1}),\label{eq:agg_budget}
\end{equation}
where $G_{t}=\bar{g}y_{t}$ is government spending on public goods and $X_t$ is spending on weapons. Expanding defense production requires
building new capacity or converting civilian plants to military lines;
accordingly, changing weapons output entails a convex adjustment cost
$\Phi(X_{t},X_{t-1})=\frac{1}{2}\varphi\left(1-\frac{X_{t}}{X_{t-1}}\right)^{2}X_{t}$,
with $\varphi\ge 0$.

Clearing in the labor market implies
\[
h_{t}=\int^{1}_{0}h_{t}(j)\,dj=\int^{1}_{0}\frac{y_{t}(j)}{A_{t}}\,dj=\frac{y_{t}}{A_{t}}\int^{1}_{0}\left(\frac{p_{t}(j)}{p_{t}}\right)^{-\epsilon}\,dj=\frac{y_{t}}{A_{t}},
\]
yielding the aggregate production function
\begin{equation}
y_{t}=A_{t}h_{t}.\label{eq:agg_production}
\end{equation}

The government purchases civilian public goods $G_{t}=\bar{g}y_{t}$,
finances the net firm subsidy $(\bar{\tau}_{t}-\xi_{t})w_{t}h_{t}$,
procures weapons $X_{t}$, and pays adjustment cost $\Phi(X_{t},X_{t-1})$ for changing weapons output using revenues from the income tax $\tau(w_{t}h_{t}+\Pi_{t})$
and one-period real debt $B_{t}$.  The government budget constraint in real terms is
\begin{equation}
B_{t}=\left(1+r_{t-1}\right)B_{t-1}+X_{t}+\Phi(X_{t},X_{t-1})+G_{t}+(\bar{\tau}_{t}-\xi_{t})w_{t}h_{t}-\tau w_{t}h_{t}-\tau\Pi_{t}.\label{eq:bond_LoM}
\end{equation}

We further assume that weapons expenditure is subject to a standing lower bound
\begin{equation}
X_{t}\ge\chi y_{SSS},\label{eq:chi}
\end{equation}
where $y_{SSS}$ denotes peacetime steady-state output under flexible prices
and $\bar{\tau}_{t}=0$.\footnote{Specifically, $y_{SSS}$ solves \eqref{eq:household_opt_c}, \eqref{eq:household_opt_h}, \eqref{eq:flex_price_optimal}, \eqref{eq:agg_budget}, and \eqref{eq:agg_production} evaluated at $A_{t}=1$, $\xi_{t}=0$, $\bar{\tau}_{t}=0$, and $X_{t}=\chi y_{SSS}$.}
This floor ensures that the country maintains a positive defense stockpile
during peacetime even though the outbreak of war is unanticipated.

\subsection{War and peace dynamics}
\label{subsec:war_peace_dynamics}

War begins unexpectedly at $t=0$, indicated by the discrete regime variable
$\Theta_{t}=1$. Because the government does not anticipate the onset of war,
we abstract from preventative peacetime stockpiling and focus on optimal
policy once hostilities break out. Each quarter, an ongoing conflict ends
with constant probability $p_{peace}$, transitioning to peacetime ($\Theta_{t}=0$),
which is an absorbing state.

War destruction operates through two channels. First, enemy forces attrit
the domestic weapon stock $Z_{t}$ according to the Lanchester law of motion
\eqref{eq:Z_LoM}. Second, conflict depresses aggregate TFP according to
\begin{equation}
\log\left(A_{t}\right)=\log\left(\bar{A}_{t}\right)-\bar{\Gamma}_{t}-\Gamma_{t},\label{eq:A_def}
\end{equation}
where exogenous productivity $\bar{A}_{t}$ follows the AR(1) process
\[
\log\left(\bar{A}_{t}\right)=\left(1-\rho^{A}\right)\left(-\frac{\left(\sigma^{A}\right)^{2}}{2(1-(\rho^{A})^{2})}\right)+\rho^{A}\log\left(\bar{A}_{t-1}\right)+\varepsilon^{A}_{t},\qquad\varepsilon^{A}_{t}\sim \mathcal{N}\left(0,(\sigma^{A})^{2}\right),
\]
and $\Gamma_{t}$ captures the contemporaneous flow of war damage to productivity,
\begin{equation}
\Gamma_{t}=\Gamma(Z^{*}_{t-1}/Z_{t-1},\Theta_{t}).\label{eq:gamma_def}
\end{equation}
Damages increase in the ratio of enemy to domestic weapons: $\Gamma_{t}\rightarrow 0$
as $Z_{t-1}\gg Z^{*}_{t-1}$ and $\Gamma_{t}\rightarrow\infty$ as $Z_{t-1}\ll Z^{*}_{t-1}$.
We adopt the specification $\Gamma(x,\Theta)=\Theta\eta\sqrt{x}$, with $\eta>0$.
Past damage flows accumulate into the predetermined destruction stock $\bar{\Gamma}_{t}$ according to
\begin{equation}
\bar{\Gamma}_{t}=\rho^{A}(\bar{\Gamma}_{t-1}+\Gamma_{t-1})=\sum^{t}_{n=1}\left(\rho^{A}\right)^{n}\Gamma_{t-n}.\label{eq:Gamma_bar}
\end{equation}
Declines in TFP during armed conflict are well documented empirically \citep{federle2026price,AmannGorodnichenkoTalavera2026AllocativeCostWar};
in particular, \citet{AmannGorodnichenkoTalavera2026AllocativeCostWar} show
that combat intensity exacerbates resource misallocation, which gradually
unwinds after hostilities cease. Consistent with that evidence, once peace
resumes ($\Gamma_{t}=0$), $\bar{\Gamma}_{t}$ decays geometrically at rate
$\rho^{A}$, capturing gradual post-war reconstruction.

\subsection{Discretionary problem under flexible prices}
\label{subsec:discretionary_flex}

We assume that the government is benevolent and cannot commit to future
policy plans, operating instead under discretion. Let $V(\Omega_{t})$ denote
the government's value function at state
\[
\Omega_{t}=\left\{ Z_{t-1},X_{t-1},\bar{\Gamma}_{t},B_{t-1},\bar{A}_{t},\xi_{t},\phi_{t},\Theta_{t}\right\},
\]
which comprises four predetermined endogenous states, the entering weapon
stock $Z_{t-1}$, lagged weapons production $X_{t-1}$, predetermined cumulative
destruction $\bar{\Gamma}_{t}$, and inherited public debt $B_{t-1}$, together
with three continuous exogenous shocks (TFP $\bar{A}_{t}$, cost-push $\xi_{t}$,
and Lanchester attrition $\phi_{t}$) and the binary Markov regime state
$\Theta_{t}\in\{0,1\}$ ($0$ in peacetime and $1$ in wartime), for eight
state variables in total.

The value function satisfies the Bellman equation
\[
V\left(\Omega_{t}\right)=\max_{c_{t},h_{t},w_{t},\Gamma_{t},\bar{\Gamma}_{t+1},X_{t},Z_{t},y_{t},r_{t},B_{t}}u\left(c_{t},h_{t}\right)+\beta\mathbb{E}_{t}\left[V\left(\Omega_{t+1}\right)\right]
\]
subject to \eqref{eq:Z_LoM}, \eqref{eq:household_opt_b}, \eqref{eq:household_opt_h},
\eqref{eq:flex_price_optimal}, \eqref{eq:bond_LoM}, \eqref{eq:chi},
\eqref{eq:A_def}--\eqref{eq:Gamma_bar}, \eqref{eq:agg_budget}, and \eqref{eq:agg_production}.
Online Appendix~\ref{subsec:app_foc_flex} states the corresponding Lagrangian,
first-order and envelope conditions, and the complementarity condition for
the weapons expenditure floor.

\begin{figure}[!tb]
\centering
\begingroup
\singlespacing
\definecolor{econblue}{RGB}{32, 74, 135}
\definecolor{combatred}{RGB}{164, 38, 44}
\definecolor{damageamber}{RGB}{180, 105, 14}
\begin{tikzpicture}[
    >=Stealth,
    module/.style={
        rectangle,
        rounded corners=5pt,
        draw=#1!85!black,
        fill=#1!8,
        line width=1.1pt,
        text width=4.9cm,
        minimum height=2.0cm,
        align=center,
        inner sep=7pt,
        font=\small
    },
    flow/.style={
        ->,
        line width=1.25pt,
        color=black!75
    },
    arrowlabel/.style={
        font=\footnotesize,
        align=center,
        text=black!90
    }
]

\node[module=econblue, text width=5.8cm] (econ) at (0, 3.8) {%
    \textbf{\color{econblue!90!black}Domestic Economy}\\[3pt]
    $y_t = \bar{A}_t \exp(-\bar{\Gamma}_t-\Gamma_t)h_t$\\[1pt]
    $y_t = c_t + G_t + X_t + \Phi(X_t,X_{t-1})$
};

\node[module=combatred] (combat) at (4.9, 0) {%
    \textbf{\color{combatred!90!black}Battlefield (Lanchester)}\\[3pt]
    $Z_t = (1-\delta)Z_{t-1} + X_t - \phi_t Z_{t-1}^*$\\[2pt]
    {\footnotesize Defending $Z_t$ vs.\ Invading $Z_t^*$}
};

\node[module=damageamber] (damage) at (-4.9, 0) {%
    \textbf{\color{damageamber!90!black}Wartime Damages}\\[3pt]
    $\Gamma_t = \Theta_t \eta \sqrt{Z_{t-1}^* / Z_{t-1}}$\\[2pt]
    $\bar{\Gamma}_t = \rho^A(\bar{\Gamma}_{t-1} + \Gamma_{t-1})$
};

\draw[flow] (econ.east) to[bend left=22]
    node[arrowlabel, above right, pos=0.48, xshift=3pt, align=left] {%
        \textbf{Weapons resupply}\\[-1pt]
        \qquad \qquad $X_t$
    } (combat.north);

\draw[flow] (combat.west) --
    node[arrowlabel, above, yshift=2pt] {\textbf{Force imbalance}}
    node[arrowlabel, below, yshift=-2pt] {$Z_{t-1}^* / Z_{t-1}$}
    (damage.east);

\draw[flow] (damage.north) to[bend left=22]
    node[arrowlabel, above left, pos=0.48, xshift=-3pt, align=right] {%
        \textbf{TFP destruction}\\[-1pt]
        $\Gamma_t,\;\bar{\Gamma}_t$ \phantom{ffffff}
    } (econ.west);

\end{tikzpicture}
\endgroup
\caption{Stylized structure of the coupled macro-conflict model, analogous to integrated assessment models in climate economics \protect\citep{annurev:/content/journals/10.1146/annurev-economics-091124-045357}. Domestic output funds weapons resupply $X_t$ to sustain the defending force $Z_t$ under Lanchester attrition against the invading force $Z_t^*$, lowering the relative force ratio $Z_{t-1}^*/Z_{t-1}$ and mitigating wartime TFP damages $(\Gamma_t, \bar{\Gamma}_t)$.}
\label{fig:model_schematic}
\end{figure}
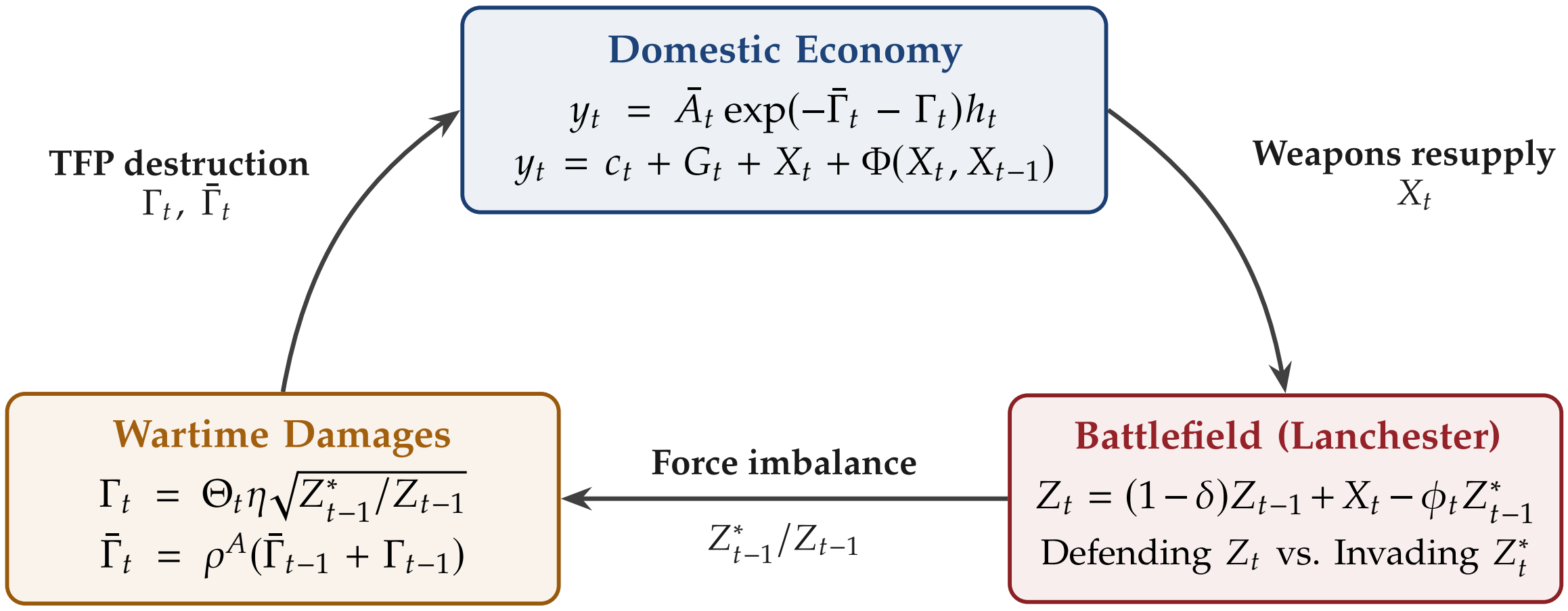

{
Figure~\ref{fig:model_schematic} illustrates the resulting closed-loop feedback
between the macroeconomy, the battlefield, and wartime productivity losses.
Domestic output finances weapons resupply $X_t$, bolstering the defending
stockpile $Z_t$ against Lanchester attrition from the invading force $Z_t^*$.
A larger domestic stockpile lowers the relative force ratio $Z_{t-1}^*/Z_{t-1}$,
curbing both flow damages $\Gamma_t$ and persistent productivity losses
$\bar{\Gamma}_t$, capturing the model's core intertemporal ``guns versus butter''
trade-off.}

\section{Calibration and numerical method}
\label{sec:Calibration-and-numerical}

{Below, we describe the calibration and numerical
solution method.} Section~\ref{sec:params} details the calibration
of standard non-military and preference parameters. Section~\ref{sec:military}
outlines the military parameters and combat specifications.
Finally, Section~\ref{sec:computational} presents the deep learning
numerical algorithm used to solve the model globally.

The model is calibrated at a quarterly frequency. Parameters are reported in Table~\ref{tab:calib}.

\subsection{Non-military parameters}

\label{sec:params}
The calibration relies as much as possible on standard values in the
literature. Regarding preferences, the discount factor $\beta$ is
such that the real rate in the deterministic steady state is {4}
percent. The elasticity of substitution across products
$\epsilon$ is $7$. The inverse of the {intertemporal}
elasticity of substitution $\gamma$ is set to $2$, and the inverse
of the Frisch elasticity $\omega$ to one. The income tax $\tau$
is set to 0.3,
a reasonable value for OECD economies. The labor subsidy $\bar{\tau}_{t}$
is set to partially undo the {steady-state} distortions
due to monopolistic competition{, taxes on wages and government spending on public goods}: it is calibrated so that, once we
introduce sticky prices in {Section~\ref{sec:Introducing-monetary-policy}}
below, the model produces a {steady-state} inflation
of around 2.0\% during peacetime.
In the flex price model the labor subsidy during peacetime $\bar{\tau}$ is
set to zero.
The government spending constant
on civilian goods $\bar{g}$ is set to $20$ percent. Parameters of
the cost-push shock are taken from \citet{CoibionGorodnichenkoWieland}.

\begin{table}[h!]
\centering
\begingroup
\singlespacing
\small
\begin{tabular}{llcl}
\toprule
Parameter & Symbol & Value & Source / Target\tabularnewline
\midrule
\multicolumn{4}{l}{\emph{Panel A: Preferences, technology, and fiscal baseline}}\tabularnewline
Steady-state productivity & $A$ & $1$ & Normalization\tabularnewline
Discount factor & $\beta$ & $0.99$ & 4\% annual real interest rate\tabularnewline
Inverse intertemporal elasticity of substitution & $\gamma$ & $2$ & Standard\tabularnewline
Inverse Frisch elasticity & $\omega$ & $1$ & Standard\tabularnewline
Elasticity of substitution among varieties & $\epsilon$ & $7$ & Standard\tabularnewline
Income tax rate & $\tau$ & $0.3$ & OECD benchmark\tabularnewline
Civilian government spending share & $\bar{g}$ & $0.2$ & \citet{federle2026price}\tabularnewline
Persistence of TFP shock & $\rho^{A}$ & $0.9372$ & \citet{federle2026price}\tabularnewline
S.d.\ of TFP shock & $\sigma^{A}$ & $0.0258$ & \citet{federle2026price}\tabularnewline
Persistence of cost-push shock & $\rho^{\xi}$ & $0.90$ & \citet{CoibionGorodnichenkoWieland}\tabularnewline
S.d.\ of cost-push shock & $\sigma^{\xi}$ & $0.0014$ & \citet{CoibionGorodnichenkoWieland}\tabularnewline
\midrule
\multicolumn{4}{l}{\emph{Panel B: Conflict and military parameters}}\tabularnewline
Lanchester constant (mean of $\log\phi$) & $\mu^{\phi}$ & $-3.788$ & Section~\ref{sec:Lanchester_computation}\tabularnewline
Lanchester constant (s.d.\ of $\log\phi$) & $\sigma^{\phi}$ & $0.301$ & Section~\ref{sec:Lanchester_computation}\tabularnewline
Relative enemy weapon stockpile & $Z^{*}/Z_{0}$ & $4.06$ & Section~\ref{sec:Lanchester_computation}\tabularnewline
Weapons depreciation rate & $\delta$ & $0.025$ & \citet{federle2026price}\tabularnewline
Minimum peacetime weapons expenditure & $\chi$ & $0.035$ & NATO target (3.5\% of $y_{SSS}$)\tabularnewline
Transition probability to peacetime & $p_{peace}$ & $1/8$ & \citet{federle2026price} (8-quarter mean)\tabularnewline
War damage sensitivity of TFP & $\eta$ & $0.007$ & TFP $=0.7$ at $t=16$ \citep{federle2026price}\tabularnewline
Weapons production adjustment cost & $\varphi$ & $5$ & Peak $X_{t}$ at $t=16$ \citep{federle2026price}\tabularnewline
\midrule
\multicolumn{4}{l}{\emph{Panel C: Sticky-price extension (Section~\ref{sec:Introducing-monetary-policy})}}\tabularnewline
Calvo price-stickiness parameter & $\theta$ & $0.62$ & \citet{federle2026price}\tabularnewline
Peacetime labor subsidy & $\bar{\tau}$ & $0.165$ & 2\% annual peacetime inflation\tabularnewline
\bottomrule
\end{tabular}
\endgroup
\caption{{Quarterly calibration of the structural model. In the flexible-price baseline (Sections~\ref{sec:model}--\ref{sec:results}), prices are flexible ($\theta=0$) and the peacetime labor subsidy is set to zero ($\bar{\tau}=0$). In the model, war starts from the peacetime steady state so $Z^{*}/Z_{SSS}=Z^{*}/Z_{0}=4.06$. Quarterly TFP shock parameters convert the annual AR(1) estimates in \protect\citet{federle2026price} via $\rho^{A}=0.7715^{1/4}$ and $\sigma^{A}=0.0471\sqrt{(1-(\rho^{A})^{2})/(1-0.7715^{2})}$.}}
\label{tab:calib}
\end{table}

\subsection{Military parameters}

\label{sec:military} We calibrate the Lanchester model as described
in section \ref{sec:Lanchester_computation} above. We consider that
the two countries start the war with the same stockpile of weapons
as Russia and Ukraine did when hostilities started in February 2022.
This amounts to an estimated $Z^{*}/Z_{0}=4.06$ ratio.
Because we assume war happens when the domestic economy is at its
steady state during {peacetime}, this requires setting
$Z^{*}=4.06Z_{SSS}$. As the country
does not expect war to happen, its steady-state weapons stock is determined
by the minimum expenditure {on} weapons $\chi$,
its {steady-state} output $y_{SSS}$ and its depreciation
rate $\delta$: $Z_{SSS}=\chi y_{SSS}/\delta$. Weapons depreciation
$\delta$ is set to 2.5\% quarterly. We set the value of $\chi$ to
approximately 3.5\% of GDP, in line with
North Atlantic Treaty Organization (NATO) targets. Later we consider
alternative scenarios regarding the relative size of the two countries'
weapons stocks.

The remaining parameters are taken from \citet{federle2026price}.
The average length of war is $8$ quarters ($2$ years), so that $p_{peace}=1/8$.
Finally, we calibrate the impact of weapons on TFP, $\eta$, and adjustment
cost $\varphi$, such that if we start with $Z^{*}=4.06Z_{SSS}$,
after $16$ periods of war TFP equals $0.7$ and weapons output peaks.
This matches the data from \citet{federle2026price} on war's impact
on TFP and weapons output of belligerents. We find that $\eta=0.007,$
and $\varphi=5$.

\subsection{Computational method}
\label{sec:computational}
Simulating the war and peace transitions
requires solving the model's stochastic equilibrium globally,
as local perturbation techniques fail to capture the large, discrete
regime switch and the associated nonlinearities. Global solution is
computationally demanding: the state space has
seven continuous state variables, four endogenous ($Z_{t-1},X_{t-1},\bar{\Gamma}_{t},B_{t-1}$)
and three continuous shocks ($\bar{A}_{t},\xi_{t},\phi_{t}$), plus
a discrete Markov shock $\Theta_{t}\in\{0,1\}$. To overcome the curse
of dimensionality of traditional grid-based methods,
we employ the Deep Equilibrium Nets (DEQN) framework \citep{AzinovicEtAl}.
We approximate the optimal policy functions with multi-layer neural
networks and train them along simulated economic trajectories. The network weights are updated iteratively using stochastic gradient descent to minimize a Huber loss defined over the normalized residuals of the equilibrium conditions. This focuses computational effort on the ergodic set of the state space. Complete implementation details, hyperparameter specifications, the Markov-switching integration scheme, and numerical accuracy diagnostics across simulated war and reconstruction paths (Table~\ref{tab:equation_residuals}) appear in Online Appendix~\ref{sec:DEQN-algorithm}.

\section{Quantitative results}
\label{sec:results}

{We next turn to the model's quantitative predictions.}
Section~\ref{subsec:war_results} analyzes the quantitative dynamics
of an unexpected war, detailing the evolution of military stockpiles,
macroeconomic variables, and battle shocks. Section~\ref{subsec:peace_results}
examines post-conflict peacetime reconstruction paths. Finally, Section~\ref{subsec:robustness_results}
evaluates the robustness of the findings to alternative assumptions
regarding enemy strength and highlights model limitations.

\subsection{War}

\label{subsec:war_results}

\begin{figure}[!th]
\centering
\includegraphics[width=1\linewidth]{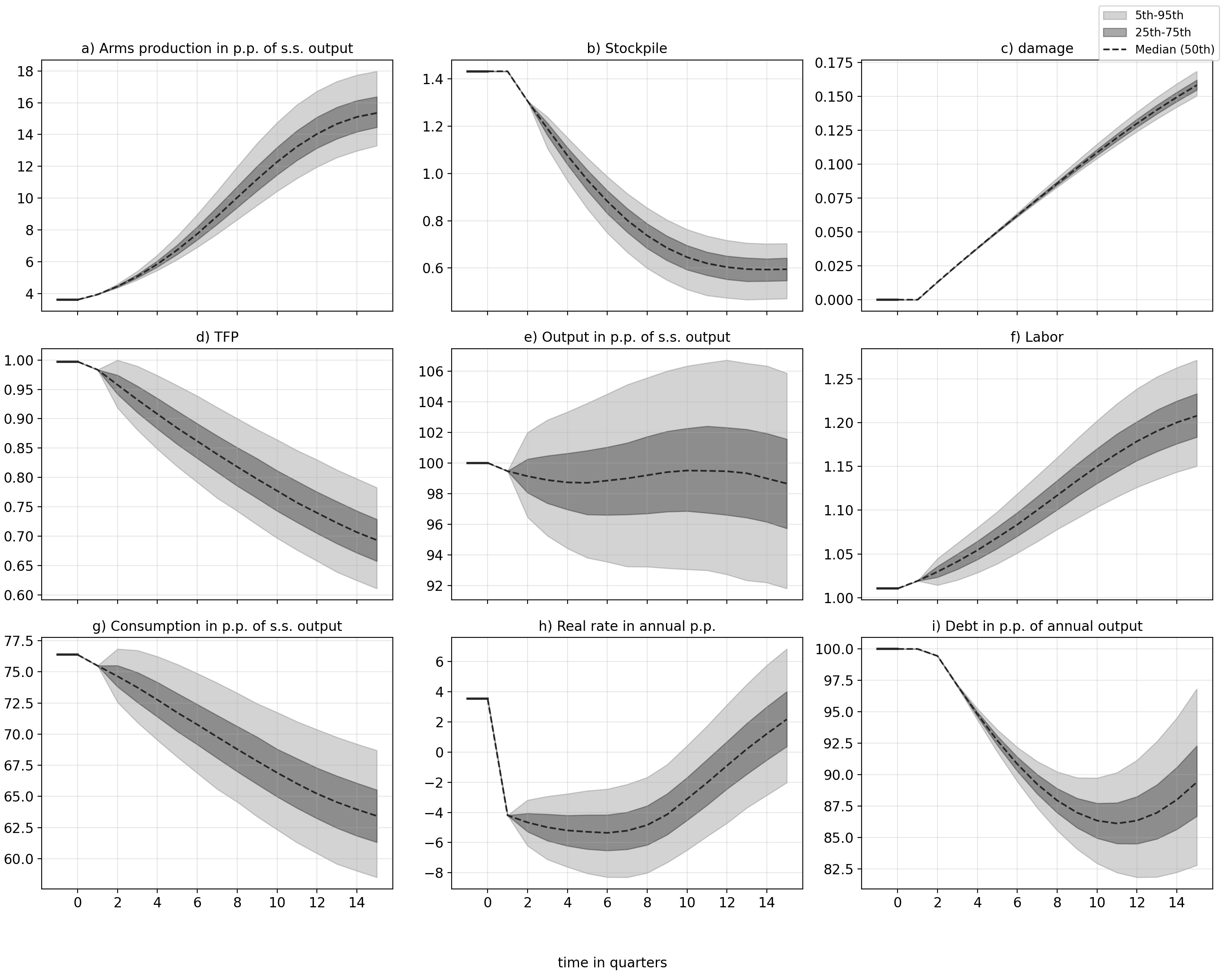}
\caption{{Wartime dynamics in the baseline flexible-price model under discretion (quarters on horizontal axis). Starting from the peacetime stochastic steady state with public debt at 100\% of annual GDP, war begins unexpectedly at $t=0$ and we simulate $8{,}192$ paths over 16 quarters conditional on ongoing conflict ($\Theta_{t}=1$) across realizations of TFP, cost-push, and Lanchester attrition shocks. Dashed lines denote medians; dark and light shaded bands denote 50\% and 90\% interquantile ranges.}}
\label{fig:=00003D00003D000020war_real}
\end{figure}

We start by analyzing the dynamics of a war. To this end, we consider
that the economy is at its {peacetime} steady state\footnote{This is the steady state of an economy that is expected to remain
forever in peace, where agents anticipate that cost-push and TFP shocks
may happen but the realization is set to zero.} and set
an initial debt level of 100\% of (annual) GDP when the war starts. Once the war starts, we randomly sample paths for the Lanchester,
TFP and cost-push shocks to produce a ``fan chart'' displaying the
evolution of the probability density for the different variables.
We analyze peace by assuming a $16$-period (4 years) war and choose
the median of the state variables at the onset of peace.\footnote{The fan charts are computed as follows: for the {wartime}
chart{,} we assume that the economy starts at the
stochastic steady state and set debt to an initial value. We then
simulate $8192$ different shock realizations for $16$ periods. For
the peace series{,} we take the next states of the
previous simulations and compute their median and take this as the
starting state. We then again simulate $8192$ different shock realizations
for another $16$ periods.}

\paragraph{Military variables.}

The first row in Figure~\ref{fig:=00003D00003D000020war_real} displays
the dynamics of key military variables after the onset of the war.
The dark shaded areas account for 50\% of the probability mass and
the light ones for 90\%. The dashed line is the median. Panel (a)
of Figure~\ref{fig:=00003D00003D000020war_real} shows how, once
the war starts, weapons production $X_{t}$ increases progressively
from the peacetime minimum of $3.5\%$ of steady state output to around 16\%. This path reproduces
the empirical evidence presented by \citet{federle2026price}, as
discussed above in Section \ref{sec:Calibration-and-numerical}, though
it exaggerates its amplitude. The increase in weapons production helps
stabilize the initial decline in the total stockpile of weapons $Z_{t}$,
shown in panel (b) of Figure~\ref{fig:=00003D00003D000020war_real}.
Given the assumption of constant enemy weapons $Z^{*}$, the onset
of the war leads to {faster destruction of the domestic
weapon stock than new weapons production can replace.} After a couple
of years the stockpile becomes stable. This is consistent with the
dynamics of the Ukrainian domestic weapons stockpiles during the Russian
invasion displayed in Figure \ref{fig:stocks_data}: in the initial
two years stockpiles declined to around half, and from then on, they
remain roughly stable (blue area).\footnote{In the Ukrainian case, the total stock increased due to weapons from
foreign partners (solid green area), not captured by the model.} Panel (c) of Figure~\ref{fig:=00003D00003D000020war_real} displays
the cumulative damage, which steadily increases as war destruction
evolves.

The rationale for these dynamics is the following. During peacetime,
the marginal utility of damage avoidance is zero. We assume that the
planner's anticipation of the war is entirely captured in the military
spending target similarly to how {NATO} targets 3.5\%
of GDP for its {members; therefore,} we set the probability
{that} a war occurs to zero and {impose}
a lower bound on spending of $3.5\%$ of {steady-state}
output. Once the war starts, the government {starts}
spending on weapons. This reflects an intertemporal ``guns versus
{butter}'' trade-off: the government is willing
to {sacrifice} consumption today to build up a stock
of weapons to avoid war-related destruction tomorrow. Absent any friction,
the government would frontload weapon expenditure to minimize future
damage. The presence of adjustment costs forces the government to
proceed progressively, increasing the economic damage with the consequences
we describe next.

\paragraph{Macro variables.}

We turn to real macroeconomic variables. Output declines progressively
after the onset of the war (panel e of Figure~\ref{fig:=00003D00003D000020war_real}).
Its median declines {by} almost 2\% {relative
to} pre-war levels after 4 years of conflict, and a lower tail leads
to declines as large as 8 percent. This is in line with the empirical
evidence in \citet{balima2026macroeconomics}, \citet{federle2026price},
and \citet{benmelech2025economic}. Output falls due to TFP decline
(panel d). The cumulative war destruction reduces TFP, such that TFP
falls to 70\% after 16 quarters (4 years){,} in line
with empirical evidence.\footnote{Notice that the decline in TFP is a calibration target.}

The decline in output leads to a decline in real wages (not shown).
This forces households to progressively reduce consumption (panel
g) and increase labor supply (panel f). In the first quarters of the
war, households try to save as a precaution {against}
future income declines: that increases the demand for public debt,
depressing the real interest rate (panel h). The median real rate
falls by 7 p.p. in the first quarter of the war. This decline in the
real rate reduces the financial burden for the government, allowing
it to ramp up expenditure on weapons production while debt-to-GDP ratio declines
by more than 12 {p.p. (panel i)}. The decline in
debt reinforces the reduction of the real rate, as the supply of the
only savings instrument in the economy is curtailed. The decline in
the {debt-to-GDP} ratio is a key empirical point
discussed by \citet{benmelech2025economic}: despite declining tax
collection due to lower output and expanding military expenditure,
war economies do not experience an increase in debt.

If the war continues for more than three years, the previous fiscal
dynamics progressively change. As output keeps on falling, tax revenues
decline and the government is forced to increase its debt issuance
to fund the growing military needs. The real interest rate was already
increasing after two years of war, due to declining demand for debt
by households in a context of falling income. Three years after the
start of the conflict, consumption has declined {by}
around 10 p.p., similar to evidence collected by \citet{balima2026macroeconomics}.
The increase in debt leads to a progressive rise in the real rate,
which feeds back into deteriorating public finances and the need to
issue more debt.

{Not surprisingly, households suffer} as the war
progresses{, facing} a fall in consumption and leisure
in order to support the war effort in {an economy
shrinking due to cumulative war damage.}

\paragraph{The impact of a lost battle.}

\begin{figure}[!th]
\centering
\includegraphics[width=1\linewidth]{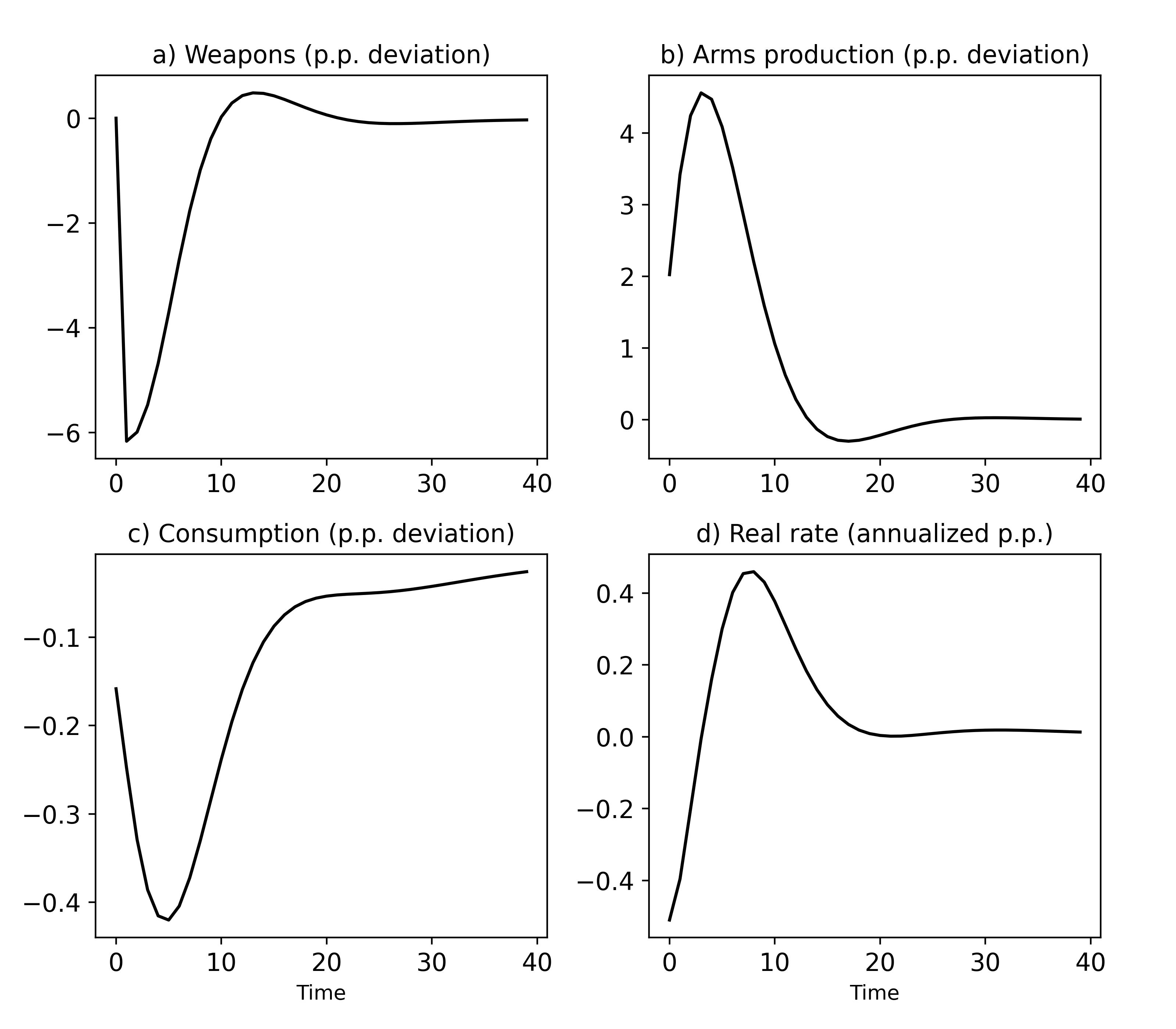}
\caption{{Generalized impulse response functions to a one-standard-deviation positive innovation ($+\sigma^{\phi}$) to the log Lanchester attrition parameter $\log\phi_{t}$ in the baseline flexible-price model (quarters after the shock on horizontal axis). Starting from the peacetime stochastic steady state, we simulate $1{,}024$ wartime paths ($\Theta_{t}=1$) for 5 quarters, apply the $+\sigma^{\phi}$ shock in quarter 6 on the shocked branch while holding all random shock draws identical across paired shocked and baseline paths, and plot mean percentage deviations from the unshocked path.}}
\label{Lanchester_shock}
\end{figure}

Figure \ref{Lanchester_shock} displays the generalized impulse response
functions (GIRFs) to a shock to the Lanchester constant $\phi$.\footnote{They are generalized impulse responses because the model is nonlinear,
and hence the responses depend on the shock size and sign, as well
as on the state of the economy.} The GIRFs show the dynamics following a temporary increase in the
destructive capability of the enemy, which we use as a proxy for a
defeat in an important battle. This leads to a destruction in the
weapon stock of the country (panel a). The optimal reaction of the
government is to step up weapons production to compensate for the
losses (panel b). This requires issuing extra debt (not shown), which
leads to a decline in consumption (panel c). This initially depresses
the real interest rate, but it immediately overshoots, reflecting
the need to issue extra debt (panel d).

\subsection{Peace (after war)}
\label{subsec:peace_results}

\begin{figure}[!th]
\centering
\includegraphics[width=1\linewidth]{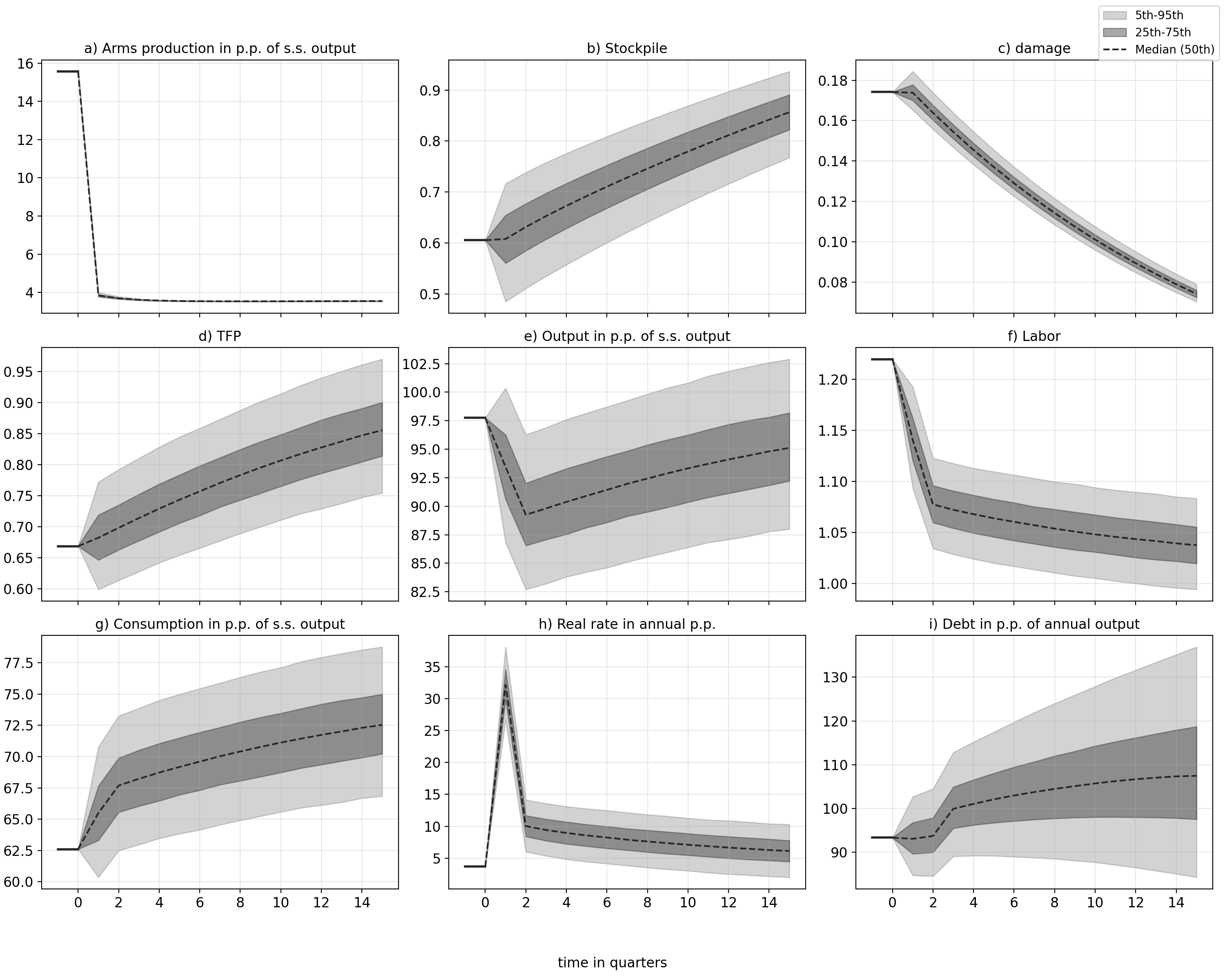}
\caption{{Post-war peacetime reconstruction dynamics in the baseline flexible-price model under discretion (quarters after peace onset on horizontal axis). War ends at $t=0$ after 16 quarters (4 years) of conflict; starting from the median end-of-war state, we simulate $8{,}192$ paths over 16 quarters in the absorbing peacetime regime ($\Theta_{t}=0$) across realizations of TFP and cost-push shocks. Dashed lines denote medians; dark and light shaded bands denote 50\% and 90\% interquantile ranges.}}
\label{fig:peace}
\end{figure}

Next, we consider the postwar reconstruction dynamics in Figure \ref{fig:peace}.
Given that war duration is a random geometric variable, we assume
that peace starts 4 years after the war onset and that the war dynamics
follow the median scenario. Peace dynamics are characterized by an
abrupt drop in arms production (panel a), a steady decline in war
damage (panel c), as well as a progressive increase in the weapon
stockpile (panel b), and in TFP (panel d), as reconstruction proceeds.
This {returns the macroeconomic dynamics to their}
peacetime steady state: initially labor drops from its wartime high
as households anticipate the recovery in wages. This drags down output
with it (panels e and f). Then as consumption recovers so does output
(panels e and g), while labor supply steadily falls as households
{can} afford to work less in an environment of growing
salaries (panel f). Notice that, in line with the empirical evidence
on post-conflict dynamics collected by \citet{balima2026macroeconomics},
the recovery is gradual.

{We highlight that the real interest rate} increases
at the end of the war, jumping from around 4\% to 33\% (panel h).
This worsens debt sustainability despite the more benign macro outlook,
as debt servicing costs increase (panel i). The increase in the real
rate reflects the change in the consumption growth trend, from decreasing
during {wartime} to increasing in peacetime: households
are less interested in savings in a context of increasing income,
so real rates {must} increase to allow public debt
{to be} rolled over.

\subsection{Robustness and limitations}

\label{subsec:robustness_results}

Figure \ref{fig:=00003D000020Robustness} in Online Appendix \ref{sec:additional_plots}
analyzes the sensitivity to alternative scenarios of the enemy's weapons
$Z^{*}$, that is, we consider how different scenarios regarding the
initial strength of the enemy affect war dynamics. As the enemy becomes
stronger (lighter lines), the incentives to stockpile more weapons
increase. Adjustment costs, however, prevent the government from rearming
fast enough. The result is an increase in the destruction capabilities
of the enemy, which leads to {a larger initial} decline
in the stock of weapons, as reflected in panel (a). Consumption falls
at a faster rate the stronger the enemy is (panel b), reflecting the
combined effect of larger public investment {in}
weapons and larger war {damage}. Conversely, when
the strength ratio is lower (solid line), the stockpile decreases
more slowly, and so does consumption.\footnote{Online Appendix~\ref{sec:dyn_attacker} extends the combat estimation to a dynamic attacker stockpile.}

It is important to highlight here three limitations of our model.
First, we consider a closed economy, so that there is no way that
the government issues debt to the rest of the world in exchange for
foreign weapons. The ability to obtain foreign resources would allow
the economy to rearm faster, {and} would limit the
need to contract consumption and increase labor supply as aggressively
during the war. Second, we abstract from sovereign default. This allows
the government to issue as much debt as necessary without facing any
increase in borrowing costs due to higher interest rates (as investors
demand extra compensation for default risk). Finally, we {abstract}
from human losses and the possibility of actually losing the war.
The government is aware that the war will end sooner or later, so
the sacrifice under consideration just amounts to foregone consumption,
not to loss of lives, losing territory, or facing a change in the
political structure following a defeat. These three limitations are
naturally key, but our hope is that the economic framework laid out
here constitutes a first step to jointly understand war and economic
dynamics.

\section{Introducing monetary policy}

\label{sec:Introducing-monetary-policy}

{In this section, we incorporate monetary policy
into the model.} Section~\ref{subsec:sticky_prices} extends the
baseline framework by introducing nominal bonds and sticky prices
via Calvo-style pricing{, so that monetary policy
is no longer neutral. Section~\ref{subsec:war_central_bank} then}
analyzes the optimal joint fiscal and monetary policy response when
fighting a war with central bank support.

\subsection{Sticky prices}

\label{subsec:sticky_prices}

One limitation of the baseline model is that monetary policy plays
no role. This may seem surprising, as monetary policy may help the
government in its war effort by stimulating the economy during the
war.

To introduce monetary policy{,} we extend the model
with nominal bonds {and} sticky prices. First, the
household's budget constraint is now
\[
p_{t}c_{t}+\tilde{B}_{t}=\left(1-\tau\right)p_{t}w_{t}h_{t}+\left(1+i_{t-1}\right)\tilde{B}_{t-1}+(1-\tau)p_t\Pi_{t},
\]
where $\tilde{B}_{t}$ are holdings of a one-period nominal bond paying
a nominal interest rate $i_{t-1}$, $\Pi_t$ are firms' profits and $p_{t}$ is the price level.
We can rewrite the budget constraint as
\[
c_{t}+{B}_{t}=\left(1-\tau\right)w_{t}h_{t}+\frac{1+i_{t-1}}{1+\pi_{t}}{B}_{t-1}+(1-\tau)\Pi_{t},
\]
where $B_{t}\equiv\frac{\tilde{B}_{t}}{p_{t}}$, and inflation is
$\pi_{t}\equiv\frac{p_{t}}{p_{t-1}}-1$,
leading to the new household first-order condition on bonds:
$$1 = \mathbb{E}_t\left[\Lambda_{t,t+1}\frac{1+i_t}{1+\pi_{t+1}}\right],$$
and define the real rates as $r_t = i_t - \pi_t$.

Second, we assume that {intermediate-good} firms
update their prices \textit{à la} Calvo: each {firm}
receives a random signal to adjust {its price} with
a probability $1-\theta$, allowing {it} to choose
a new price $P_{t}^*(j)$ to maximize the stream of expected profits,
that is:
\[
\max_{P^{*}_{t}(j)}\mathbb{E}_{t}\sum^{\infty}_{k=0}\theta^{k}\Lambda_{t,t+k}\Pi_{t+k}(j)
\]
subject to {\eqref{eq:demand_j}}, where $\Pi_{t+k}(j)\equiv\frac{P^{*}_{t}(j)}{p_{t+k}}y_{t+k}(j)-\Psi\left(y_{t+k}(j)\right),$
{denotes} profits. Firms that do not receive the
signal {keep their} prices constant: $p_{t+k}(j)=p_{t}(j).$
The problem can thus be written as
\[
\max_{P^{*}_{t}(j)}\mathbb{E}_{t}\sum^{\infty}_{k=0}\theta^{k}\Lambda_{t,t+k}\left[\frac{P^{*}_{t}(j)}{p_{t+k}}\left(\frac{P^{*}_{t}(j)}{p_{t+k}}\right)^{-\epsilon}y_{t+k}-\Psi\left(\left(\frac{P^{*}_{t}(j)}{p_{t+k}}\right)^{-\epsilon}y_{t+k}\right)\right].
\]
The Calvo parameter is calibrated to the standard value of $0.62$,
implying that on average 85\% of firms update their prices each year,
a value taken from \citet{federle2026price}. The optimality condition
is
\[
\mathbb{E}_{t}\sum^{\infty}_{k=0}\theta^{k}\Lambda_{t,t+k}y_{t+k}\left[\left(P^{*}_{t}(j)\right)^{-\epsilon}\left(p_{t+k}\right)^{\epsilon-1}-\mathcal{M}\Psi'\left(y_{t+k}(j)\right)\left(P^{*}_{t}(j)\right)^{-\epsilon-1}\left(p_{t+k}\right)^{\epsilon}\right]=0,
\]
where $\Psi'\left(y_{t+k}(j)\right)=w_{t+k}\left(1-\bar{\tau}_{t+k}+\xi_{t+k}\right)\left(A_{t+k}\right)^{-1}.$
The labor subsidy during peacetime $\bar{\tau}_t$ is set to $0.165$ and zero otherwise, as
we explain below. We assume a symmetric equilibrium in which all firms
are identical, and thus $P^{*}_{t}(j)=P^{*}_{t}$. The optimal price
is:
\begin{equation}
\frac{P^{*}_{t}}{p_{t}}=p^{*}_{t}=\mathcal{M}\frac{\mathbb{E}_{t}\sum^{\infty}_{k=0}\theta^{k}\Lambda_{t,t+k}y_{t+k}\left(p_{t+k}/p_{t}\right)^{\epsilon}\Psi'\left(y_{t+k}\right)}{\mathbb{E}_{t}\sum^{\infty}_{k=0}\theta^{k}\Lambda_{t,t+k}y_{t+k}\left(p_{t+k}/p_{t}\right)^{\epsilon-1}},\label{eq:optimal_price}
\end{equation}
where $\Psi'\left(y_{t+k}\right)=w_{t+k}\left(1-\bar{\tau}_{t+k}+\xi_{t+k}\right)\left(A_{t+k}\right)^{-1}.$
We define
\begin{align*}
\Xi^{N}_{t} & =  y_{t}w_{t}\left(1-\bar{\tau}_{t}+\xi_{t}\right)\left(A_{t}\right)^{-1}+\mathbb{E}_{t}\left[\theta\Lambda_{t,t+1}\left(1+\pi_{t+1}\right)^{\epsilon}\Xi^{N}_{t+1}\right],\\
\Xi^{D}_{t} & =  y_{t}+\mathbb{E}_{t}\left[\theta\Lambda_{t,t+1}\left(1+\pi_{t+1}\right)^{\epsilon-1}\Xi^{D}_{t+1}\right],
\end{align*}
where $p^{*}_{t}\equiv\frac{P^{*}_{t}}{p_{t}}$ is the relative optimal
price. Since all firms face the same probability $\theta$ of keeping
prices fixed, by the law of large numbers, a fraction $\theta$ will
keep them fixed and the remaining $(1-\theta)$ will optimally reset
them, so equation \eqref{eq:price_index} turns into:
\begin{equation}
1=\theta\left(1+\pi_{t}\right)^{\epsilon-1}+(1-\theta)\left(p^{*}_{t}\right)^{1-\epsilon}.\label{eq:pstar}
\end{equation}
We can define price dispersion as
\begin{equation}
\Delta_{t}\equiv\int\left(\frac{p_{t}\left(j\right)}{p_{t}}\right)^{-\epsilon}dj=\theta\left(1+\pi_{t}\right)^{\epsilon}\Delta_{t-1}+(1-\theta)\left(p^{*}_{t}\right)^{-\epsilon}.\label{eq:dispersion}
\end{equation}

The market clearing for labor is now
\begin{equation}
h_{t}=\int h_{t}\left(j\right)dj=\frac{{y_{t}}}{A_{t}}\Delta_{t},\label{eq:agg_NK}
\end{equation}
so that the aggregate production function is $y_{t}=A_{t}h_{t}\left(\Delta_{t}\right)^{-1}.$

The government now jointly decides fiscal and \textit{monetary} policy
under discretion with a budget constraint of
\begin{equation}
B_{t}=\frac{1+i_{t-1}}{1+\pi_t}B_{t-1}+X_{t}+\Phi({X_{t}},X_{t-1})+G_{t}+(\bar{\tau}_{t}-\xi_{t})w_{t}h_{t}-\tau w_{t}h_{t}-\tau\Pi_{t}.\label{eq:bond_stick}
\end{equation} Price dispersion is a new endogenous state variable
in the vector $\Omega_{t}$. Compared to the baseline, the government
in an economy with sticky prices (a ``New Keynesian'' economy) can
manipulate the real interest rate through monetary policy. Online Appendix~\ref{subsec:app_foc_disc} derives the discretionary Lagrangian, generalized Euler equations, and envelope conditions under Calvo pricing, and Online Appendix~\ref{sec:DEQN-algorithm} details their numerical implementation.

\subsection{Fighting a war with the support of a central bank}
\label{subsec:war_central_bank}

\begin{figure}[!th]
\centering
\includegraphics[width=1\linewidth]{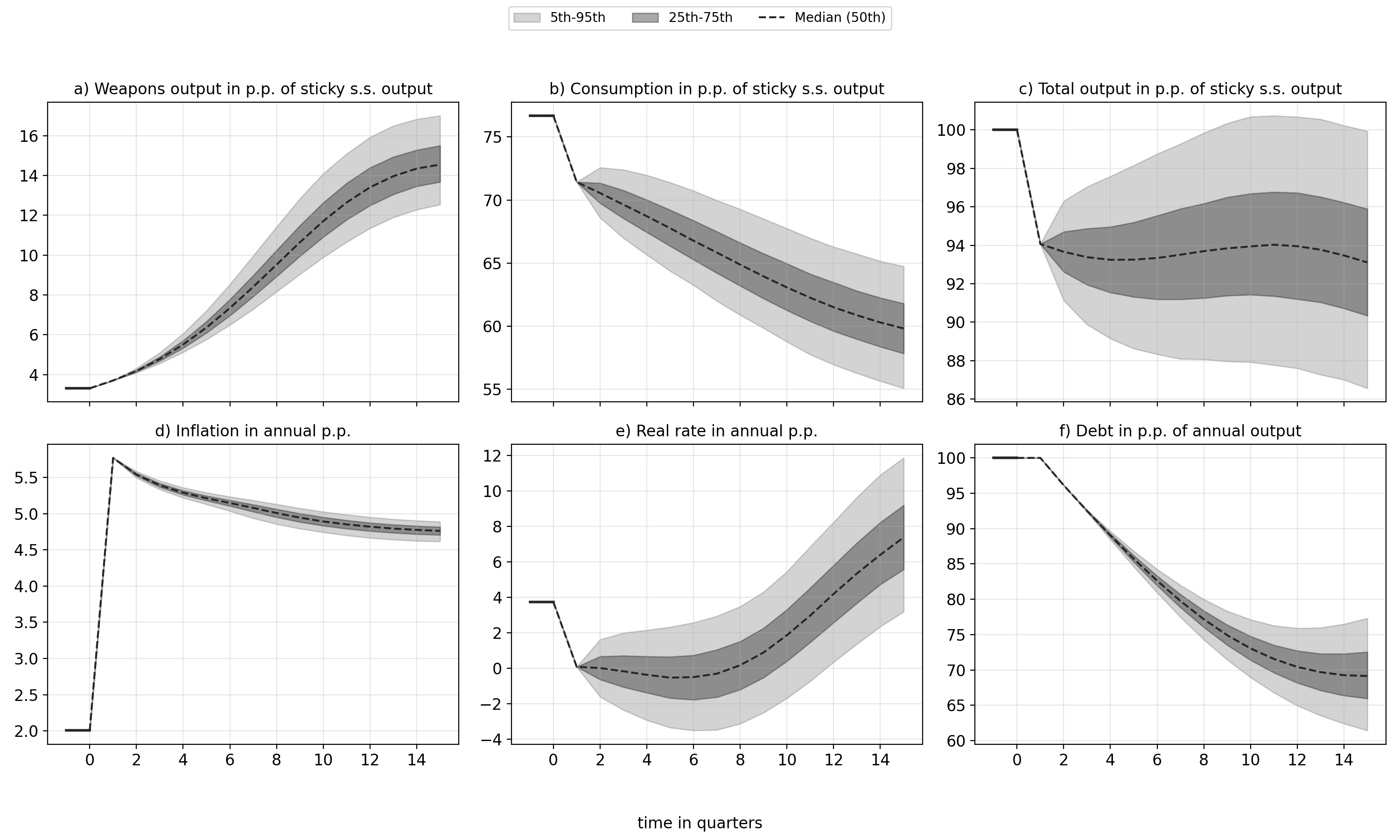}
\caption{{Wartime dynamics of selected variables under Calvo pricing and discretionary fiscal--monetary policy (quarters on horizontal axis). Starting from the peacetime stochastic steady state ($\bar{\tau}=0.165$, 2\% annualized inflation, and public debt at 100\% of annual GDP), war begins unexpectedly at $t=0$ with the labor subsidy withdrawn ($\bar{\tau}_{t}=0$). We simulate $8{,}192$ paths over 16 quarters conditional on ongoing conflict ($\Theta_{t}=1$) across realizations of TFP, cost-push, and Lanchester attrition shocks. Inflation and real interest rates are annualized. Dashed lines denote medians; dark and light shaded bands denote 50\% and 90\% interquantile ranges.}}
\label{fig:monetary_policy}
\end{figure}

Figure \ref{fig:monetary_policy} displays the war dynamics of selected
variables in the economy with sticky prices. {We}
focus first on monetary policy. Given the {government's}
lack of commitment, the government faces a time-inconsistency problem
(\citealp{KydlandPrescott1977}; \citealp{BarroGordon1983}) where,
even in peacetime, it would like to create surprise inflation to reduce
the distortions linked to monopolistic competition{, taxes on wages and government spending on public goods}. We calibrate the
labor subsidy $\bar{\tau}_t$ so that optimal inflation is 2\% during
peacetime, a common inflation target of central banks worldwide. When
the war starts, the subsidy is set to zero, in order to collect more
resources for the war effort.\footnote{This is a difference with the baseline model in the previous section,
where the subsidy was always zero.} This increases the level of markup distortion during wartime, increasing
the central bank's incentives to inflate in order to reduce this distortion.
Private sector actors (households and firms) anticipate the desire
to inflate, raising their inflation expectations. The central bank
{refrains from tightening} as aggressively as needed
to force inflation back to pre-war levels. The result is that inflation
initially increases above 5.5\%, later falling {to}
around 4.5\% (panel d). This provides a rationale for the observed
increase in inflation during military conflicts. \citet{balima2026macroeconomics}
report an increase in the price level of 37\% in the first 5 years
of war, \citet{federle2026price} of 20\%, and \citet{benmelech2025economic}
find that it increases by 41\% relative to control group countries.
In the model, the change in the price level after 5 years is 28.10\%.

The debt-to-GDP ratio falls more than in the flexible-price baseline
(panel f). The Fisher effect on debt due to the surge in inflation,
coupled with the reduced fiscal burden associated with the removal
of the subsidy, {is} responsible for this fall. Their
combined effect more than compensates {for} the fact
that the real interest rate falls by less in this case (panel e).

Compared to the baseline model, the dynamics of output and consumption
(panels b and c) experience a more abrupt decline at the start of
the war. This is a consequence of the removal of the labor subsidy
to support the war effort. The lack of a subsidy reduces labor demand
and wages (not shown). Households then work less, which explains the
initial collapse in output and consumption.

The lower output slows down the military effort of the country: despite
the higher fiscal capacity, weapons production is slower than in the
baseline (panel a). That leads to higher damage (not shown) and lower
output during the war.

\section{Conclusion}
\label{sec_conclusion}

In this paper, we develop a computational general-equilibrium model of defensive
warfare{, coupled with Lanchester battlefield attrition calibrated to data on the Russo-Ukrainian war,
to map} out the dynamic evolution of {key military and} macroeconomic variables during war and post-conflict reconstruction.
War not only physically destroys countless lives,
but also causes lasting economic damage. {During conflict, the government faces an intertemporal} ``guns versus butter'' trade-off{: diverting output toward weapons production lowers civilian consumption today, but sustains the domestic arsenal and limits persistent wartime damage to total factor productivity. Because adjustment costs slow the military buildup, battlefield losses initially outpace replacement and productivity losses mount.} {Winston Churchill's famous warning of ``blood, toil, tears, and sweat'' is borne out over time:} war entails a sustained decline in economic output below
pre-war levels, {forcing households} to work harder and consume
less. {Moreover, precautionary saving initially depresses real interest rates and lowers the debt-to-GDP ratio early in a war, whereas post-war consumption recovery drives up real rates and debt-servicing costs even as productivity and output gradually recover.}

When we extend the model by considering sticky prices {and nominal debt}, monetary policy
is no longer neutral. {Under discretion, withdrawing peacetime labor subsidies to free up fiscal resources widens markup distortions and strengthens the central bank's incentive to inflate. The resulting rise in inflation erodes the real value of public debt via the Fisher effect, easing the government's fiscal burden; however, higher markups simultaneously depress labor demand, leading to a sharper initial contraction in output and slower weapons production than under flexible prices.}

Our model could be extended in various directions in future work.
First, one could study an open economy{, allowing the government to finance rearmament through external borrowing and foreign military assistance while accounting for sovereign default risk}. Second,
it would be interesting to add strategic interaction in a game-theoretic
setting of two or more countries{, endogenizing enemy weapons production and conflict duration}. Third, military contest could be
modeled in more depth, where operational performance
depends not just on weapon stockpiling, but also on labor input{, human casualties,} and
alliance networks \citep{konig2017networks}. {Finally,}
we focus on benevolent leaders who maximize the
social welfare function of their citizens, while in reality political
bias is not uncommon \citep{jackson2007political}. Follow-up work
may account for leaders following policies that are in their own self-interest,
yet do not maximize the utility of the population at large.

\clearpage{}

\bibliographystyle{ecta}
\bibliography{bibliography}
\clearpage{}

\appendix

\pagenumbering{roman}

\counterwithin{figure}{section} \counterwithin{table}{section}

\setcounter{page}{1}
\global\long\def\appendixname{Online Appendix}%

\section*{Online Appendix}

\addcontentsline{toc}{section}{Online Appendix}

\section{Deep equilibrium nets algorithm}

\label{sec:DEQN-algorithm}

To solve the global nonlinear equilibrium of the economy across peace
and war regimes, we employ the Deep Equilibrium Nets (DEQN) algorithm
of \citet{AzinovicEtAl}, closely following the description and implementation
in \citet{nuno2025supply}.\footnote{For a textbook treatment of deep learning in economics, see, e.g.,~\citet{scheidegger2026deep},
and references therein, and \citet{FVNUNOPERLA24} for a recent review.} Let $\mathbf{x}\in\mathcal{X}\subset\mathbb{R}^{d}$ denote the vector
of state variables and $\p:\mathcal{X}\rightarrow\mathcal{Y}\subset\mathbb{R}^{M}$
denote the vector of policy and equilibrium functions. The equilibrium
system of first-order conditions and constraints derived in Appendix~\ref{sec:war-first-order-conditions}
can be written compactly as
\begin{equation}
\mathbf{G}(\x,\p)=\mathbf{0},\qquad\x\in\mathcal{X}\subset\mathbb{R}^{d}.\label{eq:FOC_example}
\end{equation}
We approximate the unknown policy function $\p(\x)$ with a neural
network $\mathcal{N}_{\boldsymbol{\nu}}(\x)$ parameterized by weights
and biases $\boldsymbol{\nu}$. Static equilibrium conditions and
multiplier definitions are imposed analytically by exact substitution
(as detailed below and in Appendix~\ref{sec:war-first-order-conditions}),
while the remaining dynamic optimality conditions, forward-looking
pricing recursions, household bond Euler equation, and complementarity
conditions form the residual vector evaluated at current and next-period
states.

\textbf{Neural network architecture.} We use densely connected feedforward
neural networks of depth $L=3$:
\begin{equation}
\mathcal{N}_{\boldsymbol{\nu}}=\mathcal{A}^{L}\circ\sigma_{L-1}\circ\mathcal{A}^{L-1}\circ\cdots\circ\sigma_{1}\circ\mathcal{A}^{1},\qquad\mathcal{A}^{\ell}(\mathbf{z})=\mathbf{W}^{\ell}\mathbf{z}+\mathbf{b}^{\ell},\label{eq:optimal_policy}
\end{equation}
where $\boldsymbol{\nu}=\{\mathbf{W}^{\ell},\mathbf{b}^{\ell}\}^{L}_{\ell=1}$
collects the trainable network parameters. Across all model
specifications, the network consists of two hidden layers of 512 neurons
each with scaled exponential linear unit (SELU) activation functions
and a linear output layer. Network outputs are mapped into economic
allocations and Lagrange multipliers via model-specific level or exponential
transformations (for strictly positive quantities such as $X_{t}=\exp(\log X_{t})$
and the Kuhn--Tucker multiplier $\mu^{\chi}_{t}=\exp(\tilde{\mu}^{\chi}_{t})$).
Training alternates between simulating batches of state trajectories
under the current policy $\mathcal{N}_{\boldsymbol{\nu}}$ and updating
$\boldsymbol{\nu}$ via the Adam optimizer \citep{kingma2014adam}
with an initial learning rate of $10^{-5}$.

\textbf{Training loss.} Let $f^{q}_{m,\boldsymbol{\nu}}(\x)$ denote
the normalized residual of equilibrium condition $m\in\{1,\dots,N_{q}\}$
in model $q$ evaluated at state $\x$. For a mini-batch of simulated states $\mathcal{B}\subset\mathcal{X}$,
the network parameters $\boldsymbol{\nu}$ are trained to minimize
the Huber loss objective augmented with soft lower-bound penalties:
\begin{align}
\ell^{q}_{\boldsymbol{\nu}}(\mathcal{B}) & =\frac{1}{N_{q}|\mathcal{B}|}\sum_{\x\in\mathcal{B}}\sum^{N_{q}}_{m=1}h_{\delta_{H}}\!\left(f^{q}_{m,\boldsymbol{\nu}}(\x)\right)+\ell_{\mathrm{bounds}}(\mathcal{B}),\nonumber \\
h_{\delta_{H}}(f) & =\begin{cases}
\tfrac{1}{2}f^{2}, & |f|\leq\delta_{H},\\
\delta_{H}(|f|-\tfrac{1}{2}\delta_{H}), & |f|>\delta_{H},
\end{cases}\label{eq:loss_function_DEQN}
\end{align}
with threshold $\delta_{H}=1$. Each equation residual $f^{q}_{m,\boldsymbol{\nu}}(\x)$
is normalized by the magnitude of its leading economic term (bounded
away from zero by a small positive constant) so that all equations
are dimensionless and comparable in scale. The term $\ell_{\mathrm{bounds}}(\mathcal{B})$
penalizes violations of the weapons expenditure floor $X_{t}\ge\chi y_{SSS}$
and numerical domain bounds using rectified linear unit ($\mathrm{ReLU}$)
penalties.

\textbf{Expectations under regime switching.} The three continuous
Gaussian innovations {(to exogenous TFP $\varepsilon^{A}_{t+1}$,
the cost-push shock $\varepsilon^{\xi}_{t+1}$, and the wartime Lanchester
attrition shock $\varepsilon^{\phi}_{t+1}$)} are integrated using
three-node Gauss--Hermite quadrature in each dimension ($3^{3}=27$
product quadrature nodes with weights $\omega_{j}$), while the discrete
peace/war indicator $\Theta_{t}\in\{0,1\}$ transitions according
to the Markov chain with transition probabilities $\Pr(\Theta_{t+1}=\Theta'\mid\Theta_{t})$.
For any next-period integrand $H(\x_{t+1})$, the conditional expectation
is evaluated as
\begin{equation}
\mathbb{E}_{t}\left[H(\mathbf{x}_{t+1})\right]\approx\sum_{\Theta'\in\{0,1\}}\Pr(\Theta_{t+1}=\Theta'\mid\Theta_{t})\sum^{3^{3}}_{j=1}\omega_{j}H\!\left(\mathcal{T}(\mathbf{x}_{t},\boldsymbol{\varepsilon}^{(j)},\Theta')\right),\label{eq:war_deqn_expectation}
\end{equation}
where $\mathcal{T}$ denotes the state transition law induced by the
current policy $\mathcal{N}_{\boldsymbol{\nu}}(\x_{t})$. In the model,
peace ($\Theta_{t}=0$) is an absorbing state ($\Pr(\Theta_{t+1}=1\mid\Theta_{t}=0)=0$),
whereas war ($\Theta_{t}=1$) ends with probability $p_{peace}=\Pr(\Theta_{t+1}=0\mid\Theta_{t}=1)$.

\paragraph{Flexible prices under discretion.}

In the baseline flexible-price discretionary model ($\Delta_{t}=1$,
$\pi_{t}=0$, $p^{*}_{t}=1$), the policy network takes nine inputs
and produces eight outputs: {\small
\begin{align*}
\Omega_{t}={} & \bigl(\log\bar{A}_{t},\;\xi_{t},\;\log\phi_{t},\;\Theta_{t},\;\bar{\Gamma}_{t},\;\Delta_{t-1},\;Z_{t-1},\;\log X_{t-1},\;Z^{*}\bigr),\\
\mathbf{p}_{t}={} & \bigl(c_{t},\;i_{t},\;X_{t},\;\mu_{t},\;\iota_{t},\;\rho_{t},\;\eta_{t},\;\mu^{\chi}_{t}\bigr).
\end{align*}
} The lagged dispersion state $\Delta_{t-1}$ and multiplier $\rho_{t}$
are retained in the shared code structure although $\Delta_{t}=1$
under flexible prices. Passing the foreign weapon stock $Z^{*}$ as
a pseudo-state input allows a single trained network to solve the
model across a continuum of enemy strengths. Government debt $B_{t-1}$
and the lagged nominal interest rate $i_{t-1}$ do not affect the
real allocation and are tracked recursively in simulation via the
government budget constraint \eqref{eq:bond_LoM}. Given $\Omega_{t}$
and $\mathbf{p}_{t}$, output $y_{t}$, hours $h_{t}$, the real wage
$w_{t}$, next-period states $(Z_{t},\bar{\Gamma}_{t+1})$, and the
remaining multipliers $(\mu^{N}_{t},\mu^{D}_{t},\kappa_{t},\vartheta_{t})$
are computed analytically from the static relations in Appendix~\ref{sec:war-first-order-conditions}.

\paragraph{Calvo pricing under discretion.}

In the sticky-price discretionary model, the network maps nine inputs
into eleven outputs: {\small
\begin{align*}
\Omega_{t}={} & \bigl(\log\bar{A}_{t},\;\xi_{t},\;\log\phi_{t},\;\Theta_{t},\;\bar{\Gamma}_{t},\;\Delta_{t-1},\;Z_{t-1},\;\log X_{t-1},\;Z^{*}\bigr),\\
\mathbf{p}_{t}={} & \bigl(c_{t},\;i_{t},\;X_{t},\;\pi_{t},\;p^{*,\mathrm{aux}}_{t},\;\Xi^{N}_{t},\;\Xi^{D}_{t},\;\iota_{t},\;\rho_{t},\;\eta_{t},\;\mu^{\chi}_{t}\bigr),
\end{align*}
} where $p^{*,\mathrm{aux}}_{t}=(p^{*}_{t})^{-\epsilon}$ is the auxiliary
reset-price variable. From $\mathbf{p}_{t}$, the optimal reset price
is recovered as $p^{*}_{t}=\mathcal{M}\Xi^{N}_{t}/\Xi^{D}_{t}$, auxiliary
inflation $\pi^{\mathrm{aux}}_{t}=(1+\pi_{t})^{\epsilon}$ is recovered
from the price index \eqref{eq:pstar}, price dispersion $\Delta_{t}$
follows from \eqref{eq:dispersion}, and the multipliers $(\zeta_{t},\mu_{t},\mu^{N}_{t},\mu^{D}_{t},\kappa_{t},\vartheta_{t})$
are obtained analytically from the static first-order conditions.
Because discretionary policymakers take future private expectations
as functions of the terminal states $(\bar{\Gamma}_{t+1},\Delta_{t},Z_{t},\log X_{t})$,
the generalized Euler derivatives $\partial\mathbb{E}_{t}[F^{N}_{t+1}]/\partial\mathbf{s}_{t}$
and $\partial\mathbb{E}_{t}[G^{D}_{t+1}]/\partial\mathbf{s}_{t}$
are evaluated by automatic differentiation through the policy network.
With $J_{t}\equiv(1-\bar{\tau}_{t}+\xi_{t})y_{t}w_{t}/A_{t}$, the
normalized forward-looking pricing residuals are
\begin{align}
f^{N}_{t} & =\frac{\Xi^{N}_{t}-J_{t}-c^{\gamma}_{t}\mathbb{E}_{t}[F^{N}_{t+1}]}{J_{t}},\qquad f^{D}_{t}=\frac{\Xi^{D}_{t}-y_{t}-c^{\gamma}_{t}\mathbb{E}_{t}[G^{D}_{t+1}]}{y_{t}},\label{eq:war-deqn-pricing-residuals}
\end{align}
where $F^{N}_{t}\equiv\beta\theta c^{-\gamma}_{t}\pi^{\mathrm{aux}}_{t}\Xi^{N}_{t}$
and $G^{D}_{t}\equiv\beta\theta c^{-\gamma}_{t}(\pi^{\mathrm{aux}}_{t})^{(\epsilon-1)/\epsilon}\Xi^{D}_{t}$.

\textbf{Numerical accuracy.} To assess the accuracy of the trained
neural networks across the regions of the state space visited during
conflict and post-conflict reconstruction, we evaluate the normalized
equation residuals along the simulated fan-chart trajectories. Specifically,
we simulate $8{,}192$ paths over 16 quarters of war followed by 16
quarters of post-conflict peace reconstruction; the simulation pattern
used in the results is initialized from the median of the full distribution of end-of-war
states. Across all pooled state observations, we compute the mean,
95th, and 99.9th percentiles (labeled maximum) of the squared normalized residuals and report them in Table~\ref{tab:equation_residuals}.

\begin{table}[!th]
\centering
\begingroup
\singlespacing
\footnotesize
\setlength{\tabcolsep}{6pt}
\begin{tabular}{lrrr}
\toprule
Equilibrium condition & Mean & 95th percentile & 99.9th percentile\\
\midrule
\multicolumn{4}{l}{\textit{Panel A: Flexible prices under discretion (Online Appendix~\ref{subsec:app_foc_flex})}}\\
Weapons investment FOC \eqref{eq:flex_foc_X} & $1.727\times 10^{-5}$ & $9.829\times 10^{-5}$ & $3.873\times 10^{-4}$\\
Damage-state FOC \eqref{eq:flex_foc_Gamma} & $2.367\times 10^{-6}$ & $7.085\times 10^{-6}$ & $1.525\times 10^{-4}$\\
Weapons stock FOC \eqref{eq:flex_foc_Z} & $2.520\times 10^{-6}$ & $1.095\times 10^{-5}$ & $4.401\times 10^{-5}$\\
Consumption FOC \eqref{eq:flex_foc_c} & $9.341\times 10^{-6}$ & $2.084\times 10^{-5}$ & $3.596\times 10^{-5}$\\
Peacetime multiplier degeneracy condition & $3.056\times 10^{-6}$ & $5.923\times 10^{-6}$ & $2.667\times 10^{-4}$\\
Price-setting condition \eqref{eq:flex_price_optimal} & $5.303\times 10^{-6}$ & $1.125\times 10^{-5}$ & $3.998\times 10^{-5}$\\
Household bond Euler equation \eqref{eq:household_opt_b} & $2.137\times 10^{-7}$ & $6.421\times 10^{-7}$ & $1.125\times 10^{-5}$\\
Weapons complementarity condition \eqref{eq:app_Z_floor} & $2.593\times 10^{-7}$ & $9.508\times 10^{-7}$ & $1.425\times 10^{-5}$\\
Weapons-investment lower-bound penalty \eqref{eq:chi} & $1.299\times 10^{-6}$ & $7.840\times 10^{-6}$ & $7.075\times 10^{-5}$\\
\addlinespace
\multicolumn{4}{l}{\textit{Panel B: Sticky (Calvo) prices under discretion (Online Appendix~\ref{subsec:app_foc_disc})}}\\
Weapons investment FOC \eqref{eq:disc_foc_X} & $1.218\times 10^{-5}$ & $2.198\times 10^{-5}$ & $9.064\times 10^{-4}$\\
Damage-state FOC \eqref{eq:disc_foc_Gamma} & $6.880\times 10^{-8}$ & $2.712\times 10^{-7}$ & $2.482\times 10^{-6}$\\
Weapons stock FOC \eqref{eq:disc_foc_Z} & $2.371\times 10^{-7}$ & $1.084\times 10^{-6}$ & $1.171\times 10^{-5}$\\
Price-dispersion FOC \eqref{eq:disc_foc_Delta} & $7.286\times 10^{-7}$ & $2.317\times 10^{-6}$ & $1.850\times 10^{-5}$\\
Consumption FOC \eqref{eq:disc_foc_c} & $1.351\times 10^{-6}$ & $5.015\times 10^{-6}$ & $2.617\times 10^{-5}$\\
Peacetime multiplier degeneracy condition & $2.082\times 10^{-5}$ & $4.855\times 10^{-5}$ & $1.204\times 10^{-3}$\\
Pricing numerator recursion \eqref{eq:war-deqn-pricing-residuals} & $1.081\times 10^{-6}$ & $3.042\times 10^{-6}$ & $1.542\times 10^{-5}$\\
Pricing denominator recursion \eqref{eq:war-deqn-pricing-residuals} & $2.618\times 10^{-7}$ & $8.647\times 10^{-7}$ & $5.745\times 10^{-6}$\\
Auxiliary reset-price identity & $2.461\times 10^{-7}$ & $1.007\times 10^{-6}$ & $2.796\times 10^{-6}$\\
Auxiliary inflation identity \eqref{eq:pstar} & $2.971\times 10^{-8}$ & $9.772\times 10^{-8}$ & $2.124\times 10^{-7}$\\
Household bond Euler equation & $1.075\times 10^{-7}$ & $3.021\times 10^{-7}$ & $5.798\times 10^{-6}$\\
Weapons complementarity condition \eqref{eq:app_Z_floor} & $7.181\times 10^{-7}$ & $3.529\times 10^{-6}$ & $3.182\times 10^{-5}$\\
Weapons-investment lower-bound penalty \eqref{eq:chi} & $3.021\times 10^{-8}$ & $0$ & $3.286\times 10^{-6}$\\
\bottomrule
\end{tabular}
\endgroup
\caption{{Numerical accuracy diagnostics of the trained Deep Equilibrium Nets across simulated conflict and reconstruction paths. Columns report the mean, 95th percentile, and 99.9th percentile of the squared normalized residuals $f^{q}_{m,\boldsymbol{\nu}}(\mathbf{x})^{2}$ pooled across $8{,}192$ simulated trajectories of 16 wartime quarters ($\Theta_{t}=1$) followed by 16 post-war peacetime quarters ($\Theta_{t}=0$) initialized from the end-of-war state distribution ($262{,}144$ state observations; a squared residual of $10^{-6}$ corresponds to a $0.1\%$ unit-free error). The lower-bound row reports the squared one-sided $\mathrm{ReLU}$ penalty on $X_{t}\ge\chi y_{SSS}$, which equals zero whenever the expenditure floor is slack, which happens during war.}}
\label{tab:equation_residuals}
\end{table}

\section{Policy Lagrangians and first-order conditions}
\label{sec:war-first-order-conditions}
This section presents the Lagrangians, first-order conditions, and
envelope conditions for the policy models analyzed in the paper:
discretionary policy under flexible prices, and discretionary
policy under sticky (Calvo) prices.

Across all specifications, we use the household's intratemporal
optimality conditions \eqref{eq:household_opt_c}--\eqref{eq:household_opt_h} to substitute out
the marginal utility of consumption and the real wage:
\begin{equation}
\lambda_{t}=c^{-\gamma}_{t},\qquad w_{t}=\frac{h^{\omega}_{t}c^{\gamma}_{t}}{1-\tau}.\label{eq:app_wage_sub}
\end{equation}
Public spending is $G_{t}=\bar{g}y_{t}$, weapons adjustment costs
are $\Phi(X_{t},X_{t-1})=\frac{1}{2}\varphi\left(1-\frac{X_{t}}{X_{t-1}}\right)^{2}X_{t}$,
and the peacetime labor subsidy is $\bar{\tau}_{t}=(1-\Theta_{t})\bar{\tau}$.
Following Equations~\eqref{eq:Z_LoM}--\eqref{eq:Gamma_bar} in
the main text, $Z_{t-1}$ denotes the domestic weapon stock entering
period $t$ and $Z_{t}$ denotes the end-of-period weapon stock chosen
in period $t$ (with constant foreign stock $Z^{*}_{t-1}=Z^{*}$),
while $\bar{\Gamma}_{t}$ denotes the predetermined cumulative war
damage entering period $t$ and $\bar{\Gamma}_{t+1}=\rho^{A}(\bar{\Gamma}_{t}-\Gamma_{t})$
denotes the cumulative damage entering period $t+1$.\footnote{In the numerical code and symbolic notebooks, the weapon stock entering
period $t$ and its successor are indexed as $Z_{t}$ and $Z_{t+1}$,
corresponding to $Z_{t-1}$ and $Z_{t}$ in the main text. Also, cummulative war damages in the code and the appendix are negative but we report them positive by flipping the signs in the main text to make them easier to interpret.} Flow war damage and effective TFP are given by
\begin{equation}
\Gamma_{t}=\Theta_{t}\eta\sqrt{\frac{Z^{*}}{Z_{t-1}}},\qquad A_{t}=\exp\!\left(\log(\bar{A}_{t})+(\bar{\Gamma}_{t}-\Gamma_{t})\right).\label{eq:app_A_Gamma}
\end{equation}
Weapons expenditure is parameterized in logs as $X_{t}=\exp(\log X_{t})\ge\chi y_{SSS}$.
In addition, the end-of-period weapon stock is subject to the regime-dependent
lower bound
\begin{equation}
Z_{t}\ge\underline{Z}_{t}\equiv\Theta_{t}\underline{Z}+(1-\Theta_{t})\left((1-\delta)Z_{t-1}+\chi y_{SSS}\right),\label{eq:app_Z_floor}
\end{equation}
associated with the Kuhn--Tucker multiplier $\mu^{\chi}_{t}\ge0$
and smoothed Kanzow--Schwartz complementarity condition $\mu^{\chi}_{t}+(Z_{t}-\underline{Z}_{t})-\sqrt{(\mu^{\chi}_{t})^{2}+(Z_{t}-\underline{Z}_{t})^{2}+2\varepsilon_{\mathrm{CC}}}=0$.
Note that the lower bound on weapons in war-time is never binding and merely serves numerical stability.
In the flex price model the household's bond Euler equation \eqref{eq:household_opt_b},
\[
1+r_{t}=\frac{c^{-\gamma}_{t}}{\beta\mathbb{E}_{t}\left[c^{-\gamma}_{t+1}\right]},
\]
pins down the real interest rate $r_{t}$, and government debt
$B_{t}$ evolves recursively according to the government budget constraint
\eqref{eq:bond_LoM}.

Similarly, in the sticky price model, the bond Euler equation pins down nominal interest rate $i_t$ and yields the dynamics of $B_t$.

\subsection{Discretionary policy under flexible prices}

\label{subsec:app_foc_flex}

Under flexible prices ($\theta=0$, $\pi_{t}=0$, $\Delta_{t}=1$,
$p^{*}_{t}=1$), the benevolent government solves the Bellman equation
in Section~\ref{subsec:discretionary_flex} with state vector $\Omega_{t}=\{Z_{t-1},X_{t-1},\bar{\Gamma}_{t},B_{t-1},\bar{A}_{t},\xi_{t},\phi_{t},\Theta_{t}\}$.
Writing the static pricing blocks in the common form used across our
implementations, the period-$t$ Lagrangian is
\begin{align}
\mathcal{L}^{\mathrm{flex}}_{t}={} & \frac{c^{1-\gamma}_{t}}{1-\gamma}-\frac{h^{1+\omega}_{t}}{1+\omega}+\beta\mathbb{E}_{t}\left[V\left(\Omega_{t+1}\right)\right]+\mu_{t}\left(p^{*}_{t}-\mathcal{M}\frac{\Xi^{N}_{t}}{\Xi^{D}_{t}}\right)\nonumber \\
 & +\mu^{N}_{t}\left(\Xi^{N}_{t}-\frac{(1-\bar{\tau}_{t}+\xi_{t})y_{t}w_{t}}{A_{t}}\right)+\mu^{D}_{t}\left(\Xi^{D}_{t}-y_{t}\right)\nonumber \\
 & +\rho_{t}\left(-1+\theta(1+\pi_{t})^{\epsilon-1}+(1-\theta)(p^{*}_{t})^{1-\epsilon}\right)\nonumber \\
 & +\vartheta_{t}\left(y_{t}-\left(c_{t}+X_{t}+\Phi(X_{t},X_{t-1})+G_{t}\right)\right)+\kappa_{t}\left(h_{t}-\frac{y_{t}}{A_{t}}\right)\nonumber \\
 & +\eta_{t}\left(Z_{t}-\left((1-\delta)Z_{t-1}+X_{t}-\Theta_{t}\phi_{t}Z^{*}\right)\right)+\iota_{t}\left(\bar{\Gamma}_{t+1}-\rho^{A}(\bar{\Gamma}_{t}-\Gamma_{t})\right)\nonumber \\
 & +\mu^{\chi}_{t}\left(Z_{t}-\left[\Theta_{t}\underline{Z}+(1-\Theta_{t})\left((1-\delta)Z_{t-1}+\chi y_{SSS}\right)\right]\right),\label{eq:war-flex-lagrangian}
\end{align}
where $w_{t}=\frac{h^{\omega}_{t}c^{\gamma}_{t}}{1-\tau}$, $G_{t}=\bar{g}y_{t}$,
and $p^{*}_{t}=1$ under flexible prices (so that $1=\mathcal{M}(1-\bar{\tau}_{t}+\xi_{t})w_{t}/A_{t}$).

\paragraph{First-order conditions.}

Differentiating $\mathcal{L}^{\mathrm{flex}}_{t}$ with respect to
the contemporary variables $(\Xi^{N}_{t},\Xi^{D}_{t},h_{t},y_{t},c_{t})$
and dynamic choices $(Z_{t},\bar{\Gamma}_{t+1},\log X_{t})$ yields:
\begin{align}
\Xi^{N}_{t}:\quad & \mu^{N}_{t}-\frac{\mathcal{M}\mu_{t}}{\Xi^{D}_{t}}=0,\label{eq:flex_foc_XiN}\\
\Xi^{D}_{t}:\quad & \mu^{D}_{t}+\frac{\mathcal{M}\mu_{t}\Xi^{N}_{t}}{(\Xi^{D}_{t})^{2}}=0,\label{eq:flex_foc_XiD}\\
h_{t}:\quad & -h^{\omega}_{t}+\kappa_{t}-\frac{\omega(1-\bar{\tau}_{t}+\xi_{t})y_{t}c^{\gamma}_{t}h^{\omega-1}_{t}}{(1-\tau)A_{t}}\mu^{N}_{t}=0,\label{eq:flex_foc_h}\\
y_{t}:\quad & (1-\bar{g})\vartheta_{t}-\frac{\kappa_{t}}{A_{t}}-\mu^{D}_{t}-\frac{(1-\bar{\tau}_{t}+\xi_{t})c^{\gamma}_{t}h^{\omega}_{t}}{(1-\tau)A_{t}}\mu^{N}_{t}=0,\label{eq:flex_foc_y}\\
c_{t}:\quad & c^{-\gamma}_{t}-\vartheta_{t}-\frac{\gamma(1-\bar{\tau}_{t}+\xi_{t})y_{t}c^{\gamma-1}_{t}h^{\omega}_{t}}{(1-\tau)A_{t}}\mu^{N}_{t}=0,\label{eq:flex_foc_c}\\
Z_{t}:\quad & \eta_{t}+\mu^{\chi}_{t}+\beta\frac{\partial\mathbb{E}_{t}\left[V(\Omega_{t+1})\right]}{\partial Z_{t}}=0,\label{eq:flex_foc_Z}\\
\bar{\Gamma}_{t+1}:\quad & \iota_{t}+\beta\frac{\partial\mathbb{E}_{t}\left[V(\Omega_{t+1})\right]}{\partial\bar{\Gamma}_{t+1}}=0,\label{eq:flex_foc_Gamma}\\
\log(X_{t}):\quad & -\eta_{t}X_{t}+\vartheta_{t}\left(\frac{\varphi\left(1-\frac{X_{t}}{X_{t-1}}\right)X^{2}_{t}}{X_{t-1}}-\frac{1}{2}\varphi\left(1-\frac{X_{t}}{X_{t-1}}\right)^{2}X_{t}-X_{t}\right)+\beta\frac{\partial\mathbb{E}_{t}\left[V(\Omega_{t+1})\right]}{\partial\log(X_{t})}=0.\label{eq:flex_foc_X}
\end{align}
Equations~\eqref{eq:flex_foc_XiN}--\eqref{eq:flex_foc_y} are solved
analytically to express $(\mu^{N}_{t},\mu^{D}_{t},\kappa_{t},\vartheta_{t})$
in terms of the policy outputs, while Equations~\eqref{eq:flex_foc_c}--\eqref{eq:flex_foc_X}
enter the DEQN residual vector.

\paragraph{Envelope conditions.}

Differentiating the value function $V(\Omega_{t})$ with respect to
the inherited endogenous states $(Z_{t-1},\bar{\Gamma}_{t},\log X_{t-1})$
yields the envelope conditions used to evaluate the continuation derivatives
in \eqref{eq:flex_foc_Z}--\eqref{eq:flex_foc_X}:
\begin{align}
\frac{\partial V(\Omega_{t})}{\partial Z_{t-1}}={} & -(1-\delta)\eta_{t}-(1-\Theta_{t})(1-\delta)\mu^{\chi}_{t}\nonumber \\
 & +\frac{\Gamma_{t}}{2Z_{t-1}}\left(-\rho^{A}\iota_{t}+\frac{\kappa_{t}y_{t}}{A_{t}}+\frac{(1-\bar{\tau}_{t}+\xi_{t})y_{t}c^{\gamma}_{t}h^{\omega}_{t}}{(1-\tau)A_{t}}\mu^{N}_{t}\right),\label{eq:flex_env_Z}\\
\frac{\partial V(\Omega_{t})}{\partial\bar{\Gamma}_{t}}={} & -\rho^{A}\iota_{t}+\frac{\kappa_{t}y_{t}}{A_{t}}+\frac{(1-\bar{\tau}_{t}+\xi_{t})y_{t}c^{\gamma}_{t}h^{\omega}_{t}}{(1-\tau)A_{t}}\mu^{N}_{t},\label{eq:flex_env_Gamma}\\
\frac{\partial V(\Omega_{t})}{\partial\log(X_{t-1})}={} & -\varphi\frac{X^{2}_{t}}{X_{t-1}}\left(1-\frac{X_{t}}{X_{t-1}}\right)\vartheta_{t}.\label{eq:flex_env_X}
\end{align}
Because peace ($\Theta_{t}=0$) is an absorbing state in which $\Gamma_{t}=0$
and the weapons lower bound binds, the weapon stock does not affect
peacetime utility; accordingly, we impose the peacetime degeneracy
condition $(1-\Theta_{t})(1-\delta)(\eta_{t}+\mu^{\chi}_{t})=0$ and
gate the weapon-stock Euler equation \eqref{eq:flex_foc_Z} to wartime
($\Theta_{t}=1$).

\subsection{Discretionary policy under Calvo pricing}

\label{subsec:app_foc_disc}

Under sticky (Calvo) prices without commitment, the endogenous state
vector includes lagged price dispersion $\Delta_{t-1}$, so $\Omega_{t}=\{Z_{t-1},X_{t-1},\bar{\Gamma}_{t},\Delta_{t-1},B_{t-1},\bar{A}_{t},\xi_{t},\phi_{t},\Theta_{t}\}$.
Define the next-period pricing recursion integrands
\begin{equation}
F^{N}_{t}(\Omega_{t})\equiv\beta\theta c^{-\gamma}_{t}(1+\pi_{t})^{\epsilon}\Xi^{N}_{t},\qquad G^{D}_{t}(\Omega_{t})\equiv\beta\theta c^{-\gamma}_{t}(1+\pi_{t})^{\epsilon-1}\Xi^{D}_{t}.\label{eq:app_FN_GD_def}
\end{equation}
Because a discretionary policymaker cannot commit to future policies,
it takes the expectations $\mathbb{E}_{t}[F^{N}_{t+1}(\Omega_{t+1})]$,
$\mathbb{E}_{t}[G^{D}_{t+1}(\Omega_{t+1})]$, and $\mathbb{E}_{t}[V(\Omega_{t+1})]$
as functions of the endogenous states $\mathbf{s}_{t}\equiv(\bar{\Gamma}_{t+1},\Delta_{t},Z_{t},\log X_{t})$
chosen in period $t$. The period-$t$ discretionary Lagrangian is
\begin{align}
\mathcal{L}^{\mathrm{disc}}_{t}={} & \frac{c^{1-\gamma}_{t}}{1-\gamma}-\frac{h^{1+\omega}_{t}}{1+\omega}+\beta\mathbb{E}_{t}\left[V\left(\Omega_{t+1}\right)\right]+\mu_{t}\left(p^{*}_{t}-\mathcal{M}\frac{\Xi^{N}_{t}}{\Xi^{D}_{t}}\right)\nonumber \\
 & +\mu^{N}_{t}\left(\Xi^{N}_{t}-\left(\frac{(1-\bar{\tau}_{t}+\xi_{t})y_{t}w_{t}}{A_{t}}+c^{\gamma}_{t}\mathbb{E}_{t}\left[F^{N}_{t+1}\left(\Omega_{t+1}\right)\right]\right)\right)\nonumber \\
 & +\mu^{D}_{t}\left(\Xi^{D}_{t}-\left(y_{t}+c^{\gamma}_{t}\mathbb{E}_{t}\left[G^{D}_{t+1}\left(\Omega_{t+1}\right)\right]\right)\right)\nonumber \\
 & +\rho_{t}\left(-1+\theta(1+\pi_{t})^{\epsilon-1}+(1-\theta)(p^{*}_{t})^{1-\epsilon}\right)\nonumber \\
 & +\zeta_{t}\left(-\Delta_{t}+\theta(1+\pi_{t})^{\epsilon}\Delta_{t-1}+(1-\theta)(p^{*}_{t})^{-\epsilon}\right)\nonumber \\
 & +\vartheta_{t}\left(y_{t}-\left(c_{t}+X_{t}+\Phi(X_{t},X_{t-1})+G_{t}\right)\right)+\kappa_{t}\left(\frac{h_{t}}{\Delta_{t}}-\frac{y_{t}}{A_{t}}\right)\nonumber \\
 & +\eta_{t}\left(Z_{t}-\left((1-\delta)Z_{t-1}+X_{t}-\Theta_{t}\phi_{t}Z^{*}\right)\right)+\iota_{t}\left(\bar{\Gamma}_{t+1}-\rho^{A}(\bar{\Gamma}_{t}-\Gamma_{t})\right)\nonumber \\
 & +\mu^{\chi}_{t}\left(Z_{t}-\left[\Theta_{t}\underline{Z}+(1-\Theta_{t})\left((1-\delta)Z_{t-1}+\chi y_{SSS}\right)\right]\right).\label{eq:war-discretion-lagrangian}
\end{align}

\paragraph{First-order conditions.}

Differentiating $\mathcal{L}^{\mathrm{disc}}_{t}$ with respect to
$(\pi_{t},p^{*}_{t},\Xi^{N}_{t},\Xi^{D}_{t},h_{t},y_{t},c_{t},\Delta_{t},Z_{t},\bar{\Gamma}_{t+1},\log X_{t})$
and using the pricing recursions to substitute $c^{\gamma}_{t}\mathbb{E}_{t}[F^{N}_{t+1}]=\Xi^{N}_{t}-\frac{(1-\bar{\tau}_{t}+\xi_{t})y_{t}w_{t}}{A_{t}}$
and $c^{\gamma}_{t}\mathbb{E}_{t}[G^{D}_{t+1}]=\Xi^{D}_{t}-y_{t}$
in the consumption condition yields:
\begin{align}
\pi_{t}:\quad & \theta(\epsilon-1)\rho_{t}(1+\pi_{t})^{\epsilon-2}+\theta\epsilon\Delta_{t-1}\zeta_{t}(1+\pi_{t})^{\epsilon-1}=0,\label{eq:disc_foc_pi}\\
p^{*}_{t}:\quad & \mu_{t}+(1-\theta)(1-\epsilon)\rho_{t}(p^{*}_{t})^{-\epsilon}-\epsilon(1-\theta)\zeta_{t}(p^{*}_{t})^{-\epsilon-1}=0,\label{eq:disc_foc_pstar}\\
\Xi^{N}_{t}:\quad & \mu^{N}_{t}-\frac{\mathcal{M}\mu_{t}}{\Xi^{D}_{t}}=0,\label{eq:disc_foc_XiN}\\
\Xi^{D}_{t}:\quad & \mu^{D}_{t}+\frac{\mathcal{M}\mu_{t}\Xi^{N}_{t}}{(\Xi^{D}_{t})^{2}}=0,\label{eq:disc_foc_XiD}\\
h_{t}:\quad & -h^{\omega}_{t}+\frac{\kappa_{t}}{\Delta_{t}}-\frac{\omega(1-\bar{\tau}_{t}+\xi_{t})y_{t}c^{\gamma}_{t}h^{\omega-1}_{t}}{(1-\tau)A_{t}}\mu^{N}_{t}=0,\label{eq:disc_foc_h}\\
y_{t}:\quad & (1-\bar{g})\vartheta_{t}-\frac{\kappa_{t}}{A_{t}}-\mu^{D}_{t}-\frac{(1-\bar{\tau}_{t}+\xi_{t})c^{\gamma}_{t}h^{\omega}_{t}}{(1-\tau)A_{t}}\mu^{N}_{t}=0,\label{eq:disc_foc_y}\\
c_{t}:\quad & c^{-\gamma}_{t}-\vartheta_{t}-\frac{\gamma\mu^{N}_{t}\Xi^{N}_{t}}{c_{t}}-\frac{\gamma\mu^{D}_{t}(\Xi^{D}_{t}-y_{t})}{c_{t}}=0,\label{eq:disc_foc_c}\\
\Delta_{t}:\quad & -\frac{h_{t}\kappa_{t}}{\Delta^{2}_{t}}-\zeta_{t}-c^{\gamma}_{t}\mu^{N}_{t}\frac{\partial\mathbb{E}_{t}\left[F^{N}_{t+1}\right]}{\partial\Delta_{t}}-c^{\gamma}_{t}\mu^{D}_{t}\frac{\partial\mathbb{E}_{t}\left[G^{D}_{t+1}\right]}{\partial\Delta_{t}}+\beta\frac{\partial\mathbb{E}_{t}\left[V(\Omega_{t+1})\right]}{\partial\Delta_{t}}=0,\label{eq:disc_foc_Delta}\\
Z_{t}:\quad & \eta_{t}+\mu^{\chi}_{t}-c^{\gamma}_{t}\mu^{N}_{t}\frac{\partial\mathbb{E}_{t}\left[F^{N}_{t+1}\right]}{\partial Z_{t}}-c^{\gamma}_{t}\mu^{D}_{t}\frac{\partial\mathbb{E}_{t}\left[G^{D}_{t+1}\right]}{\partial Z_{t}}+\beta\frac{\partial\mathbb{E}_{t}\left[V(\Omega_{t+1})\right]}{\partial Z_{t}}=0,\label{eq:disc_foc_Z}\\
\bar{\Gamma}_{t+1}:\quad & \iota_{t}-c^{\gamma}_{t}\mu^{N}_{t}\frac{\partial\mathbb{E}_{t}\left[F^{N}_{t+1}\right]}{\partial\bar{\Gamma}_{t+1}}-c^{\gamma}_{t}\mu^{D}_{t}\frac{\partial\mathbb{E}_{t}\left[G^{D}_{t+1}\right]}{\partial\bar{\Gamma}_{t+1}}+\beta\frac{\partial\mathbb{E}_{t}\left[V(\Omega_{t+1})\right]}{\partial\bar{\Gamma}_{t+1}}=0,\label{eq:disc_foc_Gamma}\\
\log(X_{t}):\quad & -\eta_{t}X_{t}+\vartheta_{t}\left(\frac{\varphi\left(1-\frac{X_{t}}{X_{t-1}}\right)X^{2}_{t}}{X_{t-1}}-\frac{1}{2}\varphi\left(1-\frac{X_{t}}{X_{t-1}}\right)^{2}X_{t}-X_{t}\right)\nonumber \\
 & \quad-c^{\gamma}_{t}\mu^{N}_{t}\frac{\partial\mathbb{E}_{t}\left[F^{N}_{t+1}\right]}{\partial\log(X_{t})}-c^{\gamma}_{t}\mu^{D}_{t}\frac{\partial\mathbb{E}_{t}\left[G^{D}_{t+1}\right]}{\partial\log(X_{t})}+\beta\frac{\partial\mathbb{E}_{t}\left[V(\Omega_{t+1})\right]}{\partial\log(X_{t})}=0.\label{eq:disc_foc_X}
\end{align}
Equations~\eqref{eq:disc_foc_pi}--\eqref{eq:disc_foc_y} determine
the multipliers $(\zeta_{t},\mu_{t},\mu^{N}_{t},\mu^{D}_{t},\kappa_{t},\vartheta_{t})$
analytically in terms of $\rho_{t}$ and the allocations.

\paragraph{Envelope conditions.}

The envelope conditions for $(Z_{t-1},\bar{\Gamma}_{t},\log X_{t-1})$
take the same form as \eqref{eq:flex_env_Z}--\eqref{eq:flex_env_X},
and the envelope condition with respect to lagged price dispersion
$\Delta_{t-1}$ is
\begin{equation}
\frac{\partial V(\Omega_{t})}{\partial\Delta_{t-1}}=\theta(1+\pi_{t})^{\epsilon}\zeta_{t}.\label{eq:disc_env_Delta}
\end{equation}

\section{Additional plots}
\label{sec:additional_plots}

\begin{figure}[!th]
\centering
\includegraphics[width=1\linewidth]{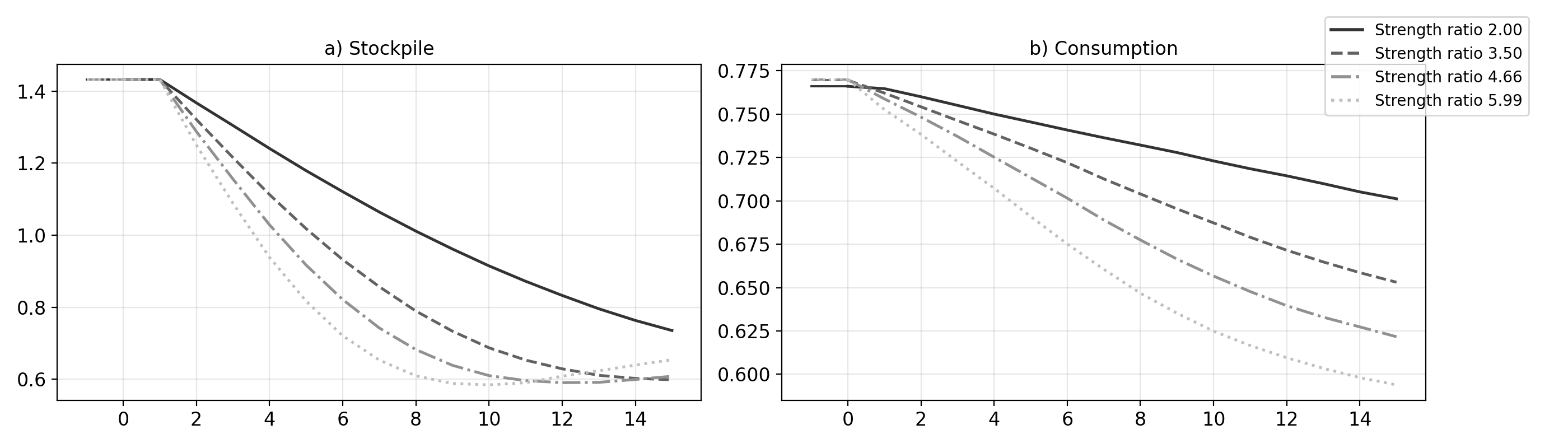}
\caption{{Sensitivity of wartime median trajectories to initial enemy weapon strength $Z^{*}$ in the baseline flexible-price model under discretion (quarters on horizontal axis; lighter lines indicate larger $Z^{*}$). Starting from the peacetime stochastic steady state, war begins unexpectedly at $t=0$. For each of four values of $Z^{*}$, we simulate $2{,}048$ paths over 16 quarters conditional on ongoing conflict ($\Theta_{t}=1$) across realizations of TFP, cost-push, and Lanchester attrition shocks, and plot the median path for each scenario.}}
\label{fig:=00003D000020Robustness}
\end{figure}

{Figure~\ref{fig:=00003D000020Robustness} reports median wartime trajectories across alternative initial enemy weapon stockpiles $Z^{*}$ in the baseline flexible-price discretionary model.}

\section{Dynamic attacker's stockpile}
\label{sec:dyn_attacker}

The baseline model in Sections~\ref{sec:Lanchester_computation} and~\ref{sec:model} holds the enemy's weapon stock constant at $Z^{*}$. Below, we relax this assumption and allow the weapon stockpiles of both the attacker and the defender to vary over time, testing whether accounting for enemy battlefield losses, war spending, and storage drawdowns alters our baseline combat calibration. Appendix~\ref{subsec:dyn_model} sets out the two-sided combat equations, the attacker's inflow specification, and the statistical model. Appendix~\ref{subsec:dyn_spending} constructs a series for Russia's war-related military spending by deducting non-war budget items. Finally, Appendix~\ref{sec:appendixD_results} reports the Bayesian posterior estimates of the Lanchester parameters and compares them with the baseline estimates in Section~\ref{sec:Lanchester_computation}.

\subsection{Model for a dynamic attacker}
\label{subsec:dyn_model}

In this section, we consider a version of the combat model where the
weapon stockpiles vary for both the attacker and the defender:
\begin{align}
Z_{t} & =\left(1-\delta\right)Z_{t-1}+X_{t}-\phi_{t}Z^{*}_{t-1},\label{eq:dyn_Z_home}\\
Z^{*}_{t} & =\left(1-\delta\right)Z^{*}_{t-1}+X^{*}_{t}-\phi^{*}_{t}Z_{t-1}.\label{eq:dyn_Z_enemy}
\end{align}
Domestic inflows $X_{t}$ follow equation~\eqref{eq:app_X}, while the attacker's inflows are modeled as
\begin{equation}
X^{*}_{t}=\alpha^{*}S^{*}_{t}+\theta_{R}R^{*}_{t},\label{eq:dyn_X_enemy}
\end{equation}
where $S^{*}_{t}$ is Russia's real war-related military expenditure, $\alpha^{*}$ is the share of war spending converted into heavy ground equipment, $R^{*}_{t}$ is the drawdown of equipment from storage recorded in the IISS \emph{Military Balance} counts, and $\theta_{R}$ is the fraction of stored equipment reaching the active fleet.

We repeat our estimation of the Lanchester model in Section~\ref{sec:Lanchester_computation}
for both warring parties, assuming that $\phi_{t}$ and $\phi^{*}_{t}$ are jointly log-normally
distributed with correlation $\rho$. More precisely, during wartime,
\[
\left[\begin{array}{c}
\log\phi_{t}\\
\log\phi^{*}_{t}
\end{array}\right]\sim \mathcal{N}\!\left(\left[\begin{array}{c}
\mu^{\phi}\\
\mu^{\phi^{*}}
\end{array}\right],\Sigma\right),\quad\text{where}\quad\Sigma=\left[\begin{array}{cc}
(\sigma^{\phi})^{2} & \rho\sigma^{\phi}\sigma^{\phi^{*}}\\
\rho\sigma^{\phi}\sigma^{\phi^{*}} & (\sigma^{\phi^{*}})^{2}
\end{array}\right],
\]
where we estimate $\mu^{\phi},\mu^{\phi^{*}},\rho,\sigma^{\phi},\sigma^{\phi^{*}}$.
We use the same Bayesian statistical method as in Section~\ref{sec:Lanchester_computation}, combining visually confirmed Russian equipment losses from Oryx and Russian inventory counts from the IISS \emph{Military Balance} with data on Russian military spending. Overall expenditure
is reported in \citet{sipri_milex_2024}, but unlike for Ukraine,
a large share of Russian spending does not involve the war, for example,
spending on the nuclear arsenal. We use the breakdown of spending
in \citet{noauthor_russias_2023} for the year 2023 to obtain a baseline
for non-war-related spending and deduct it from the overall headline
figures.

\subsection{Russian war spending}
\label{subsec:dyn_spending}

Let $M_{y}$ be Russia's military expenditure in year $y$ in nominal
rubles \citep{sipri_milex_2024}, $P_{y}$ the consumer price
index (World Bank, $P_{2021}=1$), and $e_{2021}=73.65$ the 2021 ruble--dollar
exchange rate. The non-war block $B$ is the sum of the 2023 budget items in
\citet{noauthor_russias_2023} that do not finance the war (in millions of rubles): other
Ministry of Defense social items (pensions, social support, health, housing, education, and smaller lines, 1{,}189{,}872); applied defense R\&D (409{,}217);
National Guard (314{,}401); FSB Border Service (166{,}302); nuclear
weapons complex (49{,}266); and international obligations (14{,}839), for a total of 2{,}143{,}897 million rubles.
Note that due to secrecy we cannot make a more granular breakdown; for example,
spending on Russia's navy is still included in war spending
even though most of it goes to the construction of new hulls,
which do not help in the current conflict. We hold $B$ constant in
real terms, so that every real increase in spending goes to the war:
\[
S^{*}_{y}=\frac{M_{y}}{P_{y}\,e_{2021}}-\frac{B}{P_{2023}\,e_{2021}},\qquad\frac{B}{P_{2023}\,e_{2021}}=24.2\ \text{bn 2021 USD}.
\]
The same formula is used before the war, and annual war spending is spread uniformly across quarters and normalized by Ukraine's pre-war GDP as in Section~\ref{sec:var_construction}. Table~\ref{tab:dyn_war_spending}
shows the steps. The war share of military spending rises from 63\% in 2021
to 84\% in 2025.

\begin{table}[htbp]
\centering
\small
\begin{tabular}{lrrrrr}
\toprule
 & 2021 & 2022 & 2023 & 2024 & 2025\tabularnewline
\midrule
Military expenditure, nominal (bn RUB) & 4{,}855 & 7{,}150 & 9{,}300 & 13{,}828 & 15{,}964\tabularnewline
CPI (2021 = 1) & 1.000 & 1.137 & 1.204 & 1.306 & 1.420\tabularnewline
Real military expenditure (bn 2021 USD) & 65.9 & 85.3 & 104.9 & 143.8 & 152.7\tabularnewline
Non-war block $B$ (bn 2021 USD) & 24.2 & 24.2 & 24.2 & 24.2 & 24.2\tabularnewline
War spending $S^{*}$ (bn 2021 USD) & 41.7 & 61.2 & 80.7 & 119.6 & 128.5\tabularnewline
$S^{*}$ / real military expenditure & 63\% & 72\% & 77\% & 83\% & 84\%\tabularnewline
\bottomrule
\end{tabular}
\caption{Russia's war spending $S^{*}$: military expenditure deflated by the
CPI minus the non-war block $B$.}
\label{tab:dyn_war_spending}
\end{table}

\subsection{Estimation results}
\label{sec:appendixD_results}

\begin{figure}[htbp]
\centering
\IfFileExists{fig_stocks_dynamic.pdf}{%
\includegraphics[width=0.85\linewidth]{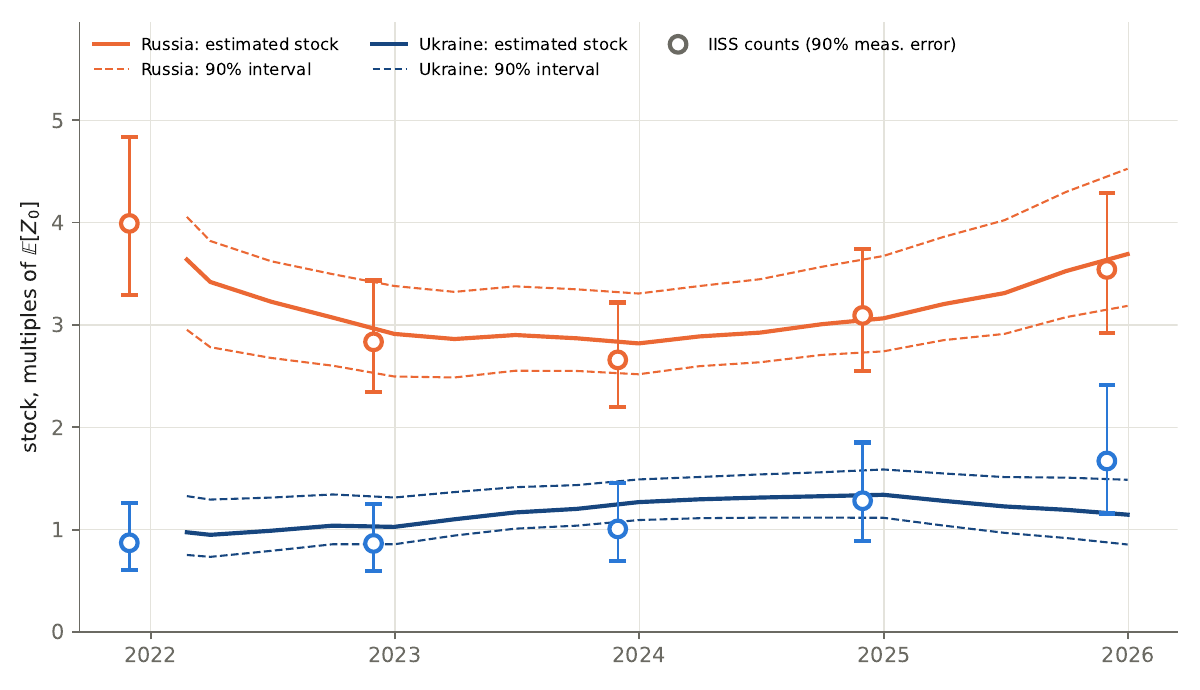}%
}{%
\fbox{\parbox{0.8\linewidth}{\centering
Figure unavailable: \texttt{fig\_stocks\_dynamic.pdf}.}}%
}
\caption{Estimated stocks of heavy ground equipment (February 2022--December 2025) in multiples of $\mathbb{E}[Z_{0}]$,
showing the posterior median (solid lines) and 90\% credible interval (dashed lines). Circles denote
IISS \emph{Military Balance} counts.}
\label{fig:dyn_stocks}
\end{figure}

Table~\ref{tab:dyn_lanchester} reports the posterior estimates
on 16 quarters (February 24, 2022 to December 2025) for the two-sided system~\eqref{eq:dyn_Z_home}--\eqref{eq:dyn_X_enemy}. All chains converge ($\hat{R}\le1.003$, minimum effective
sample size 1{,}136, 0 divergent transitions). The attrition rate of
Ukrainian equipment is $\mathbb{E}[\phi]=0.0244$ per quarter (close to $0.0239$ in Table~\ref{tab:app_lanchester}), and
Ukraine destroys about 21\% of the value of its own stock in Russian
equipment each quarter ($\mathbb{E}[\phi^{*}]=0.213$). The two constants are weakly positively correlated
($\rho=0.10$, 90\% credible interval $[-0.34,\ 0.53]$). At the start of the
war, Russia's stock is estimated to be 3.70 times Ukraine's (compared with 4.06 in Table~\ref{tab:app_lanchester}). Figure~\ref{fig:dyn_stocks}
shows the estimated stocks for both countries. Overall, relaxing the constant-$Z^{*}$ assumption leaves the defender's estimated attrition rate and initial force ratio very close to our baseline estimates in Table~\ref{tab:app_lanchester}, while Russian procurement and storage drawdowns largely offset battlefield losses over much of the sample. Treating $Z^{*}$ as constant in the macroeconomic model, complemented by the sensitivity analysis across alternative values of $Z^{*}$ in Online Appendix~\ref{sec:additional_plots}, therefore provides a solid empirical benchmark.

\begin{table}[htbp]
\centering
\small
\begin{tabular}{lcc}
\toprule
Parameter & Posterior mean & 90\% credible interval\tabularnewline
\midrule
Lanchester constant, mean of $\log\phi$: $\mu^{\phi}$ & $-3.763$ & $[-3.941,\ -3.596]$\tabularnewline
Lanchester constant, mean of $\log\phi^{*}$: $\mu^{\phi^{*}}$ & $-1.715$ & $[-2.007,\ -1.431]$\tabularnewline
Lanchester constant, s.d.\ of $\log\phi$: $\sigma^{\phi}$ & $0.285$ & $[0.205,\ 0.395]$\tabularnewline
Lanchester constant, s.d.\ of $\log\phi^{*}$: $\sigma^{\phi^{*}}$ & $0.535$ & $[0.359,\ 0.765]$\tabularnewline
Correlation of $\log\phi$ and $\log\phi^{*}$: $\rho$ & $0.10$ & $[-0.34,\ 0.53]$\tabularnewline
Mean Lanchester constant $\mathbb{E}[\phi]$ & $0.0244$ & $[0.0204,\ 0.0288]$\tabularnewline
Mean Lanchester constant $\mathbb{E}[\phi^{*}]$ & $0.213$ & $[0.155,\ 0.291]$\tabularnewline
Enemy war-start stock relative to home $Z^{*}_{0}/Z_{0}$ & $3.70$ & $[2.56,\ 4.95]$\tabularnewline
Home war-start stock $Z_{0}$ (bn 2021 USD) & $3.80$ & $[2.86,\ 5.04]$\tabularnewline
Enemy war-start stock $Z^{*}_{0}$ (bn 2021 USD) & $13.6$ & $[11.2,\ 15.4]$\tabularnewline
Home budget share into heavy equipment $\alpha$ & $0.0085$ & $[0.0008,\ 0.0177]$\tabularnewline
Enemy war-spending share into heavy equipment $\alpha^{*}$ & $0.0435$ & $[0.0307,\ 0.0545]$\tabularnewline
Share of storage drawdown reaching the fleet $\theta_{R}$ & $0.12$ & $[0.01,\ 0.38]$\tabularnewline
Ukraine stock measurement error $\sigma_{\text{obs,UA}}$ & $0.231$ & $[0.131,\ 0.361]$\tabularnewline
Russia stock measurement error $\sigma_{\text{obs,RU}}$ & $0.139$ & $[0.051,\ 0.306]$\tabularnewline
Depreciation $\delta$ (fixed) & $0.025$ & ---\tabularnewline
\bottomrule
\end{tabular}
\caption{Bayesian posterior estimates of the two-sided Lanchester combat model (Russo-Ukrainian war, February 2022--December 2025), quarterly.}
\label{tab:dyn_lanchester}
\end{table}

\end{document}